\documentclass[journal,10pt]{IEEEtran}

\ifCLASSINFOpdf

\else

\fi

\usepackage[utf8]{inputenc}
\usepackage{url}
\usepackage{cite}
\usepackage{hyperref}
\usepackage{graphicx}
\usepackage[nodisplayskipstretch]{setspace}
\usepackage{amsfonts} 
\usepackage{lipsum}
\usepackage{amsmath}
\usepackage{dsfont}
\usepackage{amssymb}
\usepackage{bbm}
\usepackage{amsmath}

\DeclareMathOperator*{\amin}{\mbox{min.}}
\usepackage[dvipsnames]{xcolor}
\usepackage{csquotes}
\usepackage[utf8]{inputenc}
\usepackage[english]{babel}
\usepackage{dsfont}
\usepackage{amsthm,amssymb}
\newtheorem{theorem}{Theorem}

\usepackage{bbm}

\usepackage{blkarray}

\usepackage{algorithmicx}
\usepackage{algpseudocode}
\usepackage[norelsize, linesnumbered, ruled, lined, boxed, commentsnumbered]{algorithm2e}
\usepackage{tikz}
\usetikzlibrary{shapes, arrows, arrows.meta, positioning,fit,backgrounds,calc}
\usepackage{pgfplots}
\pgfplotsset{compat=1.16}

\usepackage[percent]{overpic}
\usepackage[linesnumbered,ruled]{algorithm2e}
\usepackage[nodisplayskipstretch]{setspace}

\title{}
\author{}
\date{}
\allowdisplaybreaks
\title{
Goal-Oriented Status Updating for Real-Time Tracking of a Controlled Markov Source
}
\author{Saeid Sadeghi Vilni, and Risto~Wichman
\thanks{
Saeid Sadeghi Vilni and Risto Wichman are with Department of Information and Communications Engineering (DICE), Aalto University, 02150 Espoo, Finland (e-mail: Saeid.SadeghiVilni@aalto.fi; risto.wichman@aalto.fi).\\
This research has been financially supported by Business Finland 6GBridge Project 8704/31/2022.\\
}}
\PassOptionsToPackage{silent}{bar}
\begin{document}

\maketitle
\begin{abstract}
We consider a pull-based real-time tracking and control system in which a remote sink monitors a finite-state Markov source and controls its operating mode. The selected operating mode affects the source transition dynamics, while both the command and status-update links are unreliable. We study the problem of minimizing the long-term average tracking distortion and operating-mode mismatch subject to an average status-update transmission constraint. Since the sink has partial knowledge of both the source state and the operating mode applied at the source, we formulate the problem as a constrained partially observable Markov decision process and cast it as a constrained joint-belief MDP. We develop a model-aware policy based on a finite belief-state approximation, Lagrangian relaxation, and relative value iteration. We further develop a drift-plus-penalty policy and a learning-based Double deep Q-network policy that operate directly on the continuous joint-belief state. Numerical results demonstrate the effectiveness of the proposed policies and show the benefit of jointly adapting status-update requests and operating-mode commands to the available belief information.
\end{abstract}
\begin{IEEEkeywords}
Goal-oriented communication, real-time tracking, status update systems, controlled Markov source, partially observable Markov decision process, joint communication and control.
\end{IEEEkeywords}
\section{Introduction}

With the growing expansion of connectivity, Internet of Things (IoT) networks and cyber-physical systems are increasingly used in applications such as industrial automation, intelligent transportation, smart grids, and remote monitoring. In these systems, sensors observe dynamic physical processes and communicate status information to remote entities for timely estimation, decision-making, or control \cite{park2018wireless,uysal2022semantic}. Since transmitting every available sample is often inefficient, communication decisions should account for the relevance of information to the underlying task, which has motivated goal-oriented and semantics-aware communication \cite{kountouris2021semantics,gunduz2023beyond}.

For real-time tracking, the usefulness of a status update depends on how it improves the destination's knowledge of the underlying process rather than only on its freshness. Distortion-based metrics provide a natural way to capture this objective by quantifying the discrepancy between the source state and its estimate at the destination \cite{pappas2021goal,pap2,ssv1}. This task-oriented perspective becomes particularly important when the received information is subsequently used for actuation or control, since different estimation errors may have different consequences for the system operation \cite{marios1,salimnejad2026actuation}.

In many cyber-physical systems, however, the monitored process is not passive: control decisions can change its operating condition and consequently affect its future evolution. For example, changing the speed, load, or cooling level of a machine alters not only its current operation but also the likelihood of its subsequent states. Hence, communication and control become coupled over time: status information affects the controller's decisions, while the resulting commands alter the dynamics of the process being tracked. Such coupling is a fundamental aspect of wireless networked control and joint communication--control systems \cite{park2018wireless,gun1,VoI6G,salimnejad2026actuation}.

This coupling becomes more challenging when the operating command itself is conveyed over an unreliable wireless link. A failed command may leave the source in its previous operating mode, while the controller may remain uncertain about which mode is actually active. Since the operating mode determines the source evolution, this uncertainty also affects prediction of the future source state. While unreliable command delivery has been investigated in pull-based status updating systems \cite{vilni2026pull}, its effect on the transition dynamics of a controlled source introduces additional uncertainty that must be accounted for when making tracking and control decisions.

Motivated by the above discussion, we consider a pull-based real-time tracking and control system consisting of a controlled Markov source, a transceiver, and a remote sink. At each time slot, the sink jointly decides whether to request a fresh status update and which operating command to send to the source. The command determines the operating mode of the source and thereby its state-transition dynamics. Both the command and status-update transmissions are unreliable, and the objective is to jointly improve tracking accuracy and maintain a suitable operating mode under a long-term status-update transmission constraint.

As a practical example, consider wireless monitoring and control of an industrial machine, such as a conveyor belt, pump, or robotic actuator in a smart factory. A sensor monitors the machine condition, while a remote controller tracks the process and selects its operating mode. Such a setting is representative of industrial wireless sensor networks and wireless networked control systems, where sensing, communication, and actuation are coupled over unreliable wireless links \cite{gungor2009industrial,park2018wireless}, and is also aligned with 5G cyber-physical control use cases in vertical domains \cite{3gpp22104}. The control decision may depend on system-level information available at the controller, while the selected mode affects the future evolution of the machine. Since both the command and status-update links may be unreliable, the controller can have uncertain knowledge of both the machine state and the operating mode actually applied at the source. Moreover, the controller may have dedicated downlink resources for sending operating commands, while the sensor shares limited uplink resources with other devices. This motivates jointly selecting the operating command and requesting status information according to its value for the tracking and control objective, subject to a long-term status-update transmission constraint.

In this work, we study the problem of minimizing the long-term average tracking distortion and operating-mode mismatch subject to an average status-update transmission constraint. Since unreliable status-update and command channels leave the sink with partial knowledge of both the source state and its operating mode, we formulate the problem as a constrained partially observable Markov decision process (C-POMDP) and cast it as a constrained joint-belief MDP. To obtain a model-aware solution, we construct a finite approximation from beliefs generated by the actual belief dynamics and develop a stationary randomized policy using Lagrangian relaxation, relative value iteration (RVIA), and bisection search. We further develop a low-complexity drift-plus-penalty (DPP) policy and a learning-based Double deep Q-network (DDQN) policy that operate directly on the continuous joint-belief state. Numerical results compare the proposed policies with a randomized-request baseline and investigate the effects of the communication budget, channel reliability, and system parameters on the tracking and control performance.

The main contributions of this paper are summarized as follows:
\begin{itemize}
\item We study goal-oriented real-time tracking of a controlled Markov source, where the sink jointly requests status updates and selects operating commands over unreliable wireless links. The request and operating command are conveyed in the same packet, whose successful delivery determines both whether a requested status update is transmitted and whether the commanded operating mode is applied. Consequently, the absence of a requested update introduces uncertainty about the source transition dynamics.
\item We formulate the problem of minimizing the long-term average tracking distortion and operating-mode mismatch subject to an average status-update transmission constraint as a C-POMDP. To capture the coupled uncertainty caused by source evolution and unreliable command delivery, we derive a joint belief over the source state and its operating mode and cast the problem as a constrained belief-MDP.
\item We construct an $\epsilon$-reachable finite belief approximation and develop a model-aware stationary randomized policy using Lagrangian relaxation, RVIA, and bisection search. We further develop a DPP policy and a learning-based DDQN policy that operate directly on the continuous joint-belief state without belief-space discretization.
\item We provide numerical results comparing the proposed policies with a randomized-request baseline and characterize the tradeoff among tracking accuracy, operating-mode mismatch, and status-update communication resources under different system settings.
\end{itemize}

\subsection{Related Work}

The literature related to this work can be broadly divided into two directions: goal-oriented real-time tracking and status updating, and joint communication--control design in networked systems. The former focuses primarily on determining when information should be generated or transmitted according to its relevance to the estimation task, whereas the latter explicitly accounts for the interaction between communication decisions and the evolution or control of the underlying physical process.

\subsubsection{Goal-Oriented Real-Time Tracking}

Goal-oriented communication has emerged as a task-oriented paradigm in which the relevance of transmitted information is assessed with respect to the underlying estimation, inference, or decision objective \cite{uysal2022semantic,Themistoklis_Goal_Oriented_MAS}. In real-time tracking systems, this principle has been investigated through distortion, Age of Incorrect Information (AoII), Value of Information (VoI), and actuation-oriented metrics. The work in \cite{pap2} studies real-time reconstruction and remote actuation for finite-state Markov sources over wireless channels, while \cite{marios1} develops goal-oriented policies based on the cost of actuation error. The AoII metric and related scheduling policies are studied in \cite{maatouk2020age,asad2,asad1}, whereas \cite{soret2,soret1} adopt a VoI perspective and schedule transmissions according to their contribution to task-specific objectives. These directions collectively move status updating beyond freshness-only measures toward the significance of information for the task.

Another related direction studies remote estimation and inference under communication constraints and imperfect information. Remote estimation of Markov and dynamical processes over unreliable or resource-constrained channels has been investigated in \cite{chakravorty2019remote,wang2019whittle,sun1,ornee2021sampling}. More recently, timely communication has been designed directly for downstream inference quality rather than solely for information freshness. In particular, \cite{ari2026remote} studies goal-oriented status updating for real-time remote inference under two-way delays, allowing the inference loss to depend non-monotonically on information age. These works emphasize that communication decisions should depend on how received information affects estimation or inference performance.

Pull-based and belief-dependent information acquisition has also received increasing attention. Pull-based AoII minimization is considered in \cite{sennur1,sennur2}, while \cite{agheli2025pushpull} develops an integrated push-and-pull framework in which both sensing-side transmissions and receiver-side queries are optimized according to their goal effectiveness. More recently, \cite{agheli2026pull} studies goal-oriented query scheduling in a pull-based architecture with multiple sensing and actuation agents. Belief-based tracking under partial observability and unreliable communication is investigated in \cite{abol1,ssv1,vilni2026pull}, and extensions involving correlated sources and richer source dynamics are considered in \cite{2ssvl2025,vilni2026risk}. These studies demonstrate that the value of an update depends jointly on source dynamics, receiver-side information, communication reliability, and the application objective.

\subsubsection{Communication--Control Coupling}
A related line of research considers the interaction between communication and feedback control in wireless and networked control systems \cite{park2018wireless,wang2024wncs}. In \cite{ramesh2013schedulers}, state-dependent communication scheduling is jointly studied with feedback control, highlighting the coupling between communication decisions and the information available to the controller. The work \cite{demirel2017tradeoff} investigates event-triggered control over an unreliable controller-to-actuator link and characterizes the tradeoff between communication cost and closed-loop performance, while \cite{mishra2020unreliable} considers stochastic predictive control with intermittent observations and unreliable control-command transmissions. More recently, \cite{soleymani2023voi} develops a VoI-based communication policy for feedback control and characterizes the tradeoff between communication rate and regulation performance. These works establish that communication decisions in closed-loop systems should account for their effect on the downstream control task and system evolution.

More recent goal-oriented communication studies explicitly incorporate the downstream control or actuation task. In \cite{gun1}, pragmatic communication is considered for remote control of finite-state Markov processes under both push- and pull-based architectures, where the control action affects the future process dynamics. The work \cite{VoI6G} develops a VoI framework for joint communication and control in V2X systems, where the relevance of information is evaluated according to its effect on sequential control decisions. In \cite{salimnejad2026actuation}, sampling, transmission, and actuation decisions are jointly designed for a Markov source while accounting for uncertainty in the receiver-side reconstruction. Together with recent goal-oriented push- and pull-based communication models \cite{agheli2025pushpull,agheli2026pull}, these studies illustrate the growing shift from optimizing communication in isolation toward communication decisions driven by their downstream operational effect.

The closest works to the present study are \cite{gun1,vilni2026pull,salimnejad2026actuation}. The framework in \cite{gun1} also considers a finite-state Markov process whose transition dynamics depend on the remote control action. In its pull-based architecture, state acquisition precedes the control decision, and the selected control action is reliably executed. Under this information structure, the authors establish that the last received source state and the elapsed time since its reception constitute a sufficient information state for the controller. Although extensions to communication channels with packet losses are discussed in \cite{gun1}, uncertainty regarding the execution of the control action is not addressed.
In our system, the sink jointly selects the operating command and the status-update request before receiving a possible fresh observation. Since both decisions are conveyed in the same packet, the absence of a requested update leaves the sink uncertain about whether the commanded operating mode has been applied. Consequently, even for the same last received source state and elapsed time since its reception, different command and request histories can lead to different predictions of the source state. The information-state representation established in \cite{gun1} therefore cannot be directly adopted in our setting. This motivates the development of a joint-belief formulation that explicitly accounts for the coupled uncertainty about the source state and its operating mode. 
The work \cite{vilni2026pull} explicitly considers an unreliable command channel in a pull-based tracking system, but the command determines whether a status update is triggered and does not change the transition dynamics of the monitored source. In \cite{salimnejad2026actuation}, receiver-side uncertainty is explicitly incorporated into the actuation decision, while the actuation itself does not determine the future transition law of the monitored Markov source. 
In contrast, in the considered system, the sink jointly selects the status-update request and operating command before receiving a possible fresh observation; the operating command changes the transition dynamics of the controlled source, while unreliable command delivery makes the actual operating mode uncertain at the sink. Together with the unreliable status-update channel, this requires maintaining a joint belief over the source state and operating mode and jointly optimizing information acquisition and command selection under a long-term communication constraint.

\section{System Model and Problem Formulation}
\begin{figure}[!t]
\centering
\resizebox{\columnwidth}{!}{%
\begin{tikzpicture}[
    >=Latex,
    font=\small,
    source/.style={draw=green!45!black, fill=green!10, rounded corners,
                   thick, align=center, minimum width=2.25cm, minimum height=1.35cm},
    tx/.style={draw=blue!60!black, fill=blue!8, rounded corners,
               thick, align=center, minimum width=2.0cm, minimum height=1.15cm},
    sink/.style={draw=orange!70!black, fill=orange!10, rounded corners,
                 thick, align=center, minimum width=1.9cm, minimum height=1.3cm},
    arr/.style={->, thick},
    cmd/.style={->, thick, red!75!black},
    upd/.style={->, thick, blue!70!black}
]

\node[source] (src) at (0,0) {
    \textbf{Source}\\[0.5mm]
    $X(t),\,u(t)$
};

\node[tx] (tx) at (3.0,0) {
    \textbf{Transceiver}
};

\node[sink] (sink) at (6.6,0) {
    \textbf{Sink}\\[0.5mm]
    $\hat X(t),\,\hat u(t)$
};

\draw[arr] ([yshift=-0.35cm]src.east) -- ([yshift=-0.35cm]tx.west)
node[midway, below, align=center, text=black] {
    \\$X(t)$
};

\draw[arr] ([yshift=0.35cm]tx.west) -- ([yshift=0.35cm]src.east)
node[midway, above, align=center, text=black] {
    \\$o(t)$
};

\draw[cmd] ([yshift=0.35cm]sink.west) -- ([yshift=0.35cm]tx.east)
node[midway, above, align=center, text=black] {
    command channel $(p_{\rm a})$\\[-0.1mm]
    $a(t)=(r(t),o(t))$\\[0.2mm]
};

\draw[upd] ([yshift=-0.35cm]tx.east) -- ([yshift=-0.35cm]sink.west)
node[midway, below, align=center, text=black] {
    \\[2.mm]status-update channel $(p_{\rm s})$\\[-0.5mm]
    $Y(t)$
};

\node[align=center, below=0.55cm of src] {
   
};

\end{tikzpicture}%
}
\caption{System model. The source has state \(X(t)\) and mode \(u(t)\), and evolves according to \(P^{u(t)}\). The sink sends \(a(t)=(r(t),o(t))\) over the command channel with success probability \(p_{\rm a}\), where \(r(t)\) is the request and \(o(t)\) is the command. Upon receiving a request, the transceiver sends \(Y(t)\) over the status-update channel with success probability \(p_{\rm s}\). The sink maintains \(\hat X(t)\) and \(\hat u(t)\).}
\label{fig:system_model}
\end{figure}
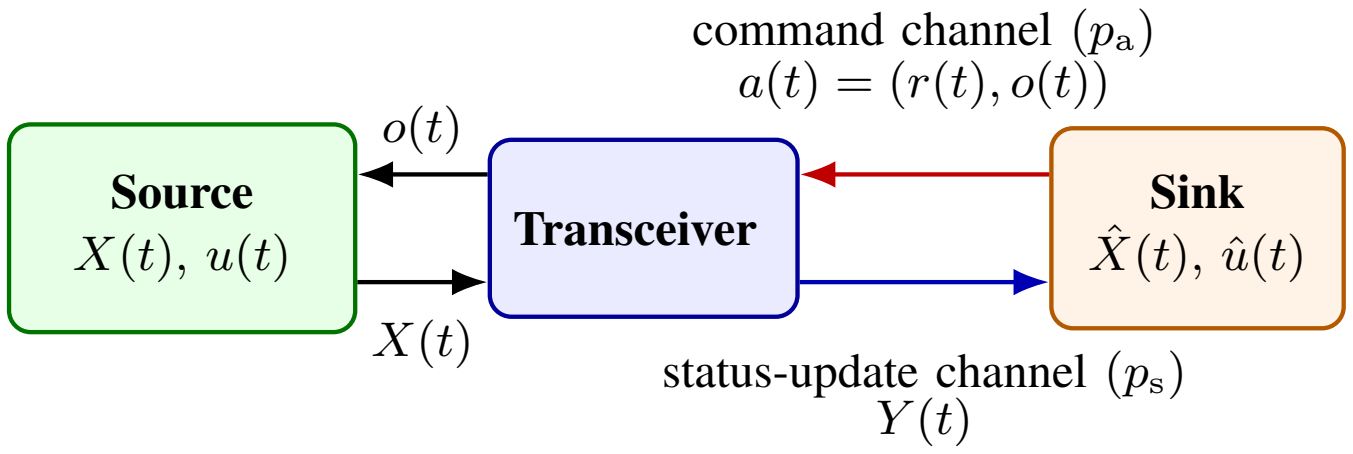

We consider a pull-based real-time tracking and control system consisting of a controlled source, a transceiver, and a sink, as shown in Fig.~\ref{fig:system_model}. The system operates in slotted time \(t=0,1,\ldots\). The transceiver observes the source state,\footnote{The controlled source and the transceiver are assumed to be co-located and connected through an ideal local interface. Hence, the source state is directly available to the transceiver, and a successfully received operating command is applied to the source without additional communication delay or error.} and the sink is interested in tracking the source in real time. At the beginning of each slot, the sink decides whether to request a status update and selects a command for the source. The request and command are sent through an error-prone command channel. Upon receiving a request, the transceiver sends a status update to the sink over an error-prone status-update channel.

\textbf{{Controlled Markov Source}}:
Let $X(t)\in\mathcal X=\{1,\ldots,N\}$ denote the state of the source process at the beginning of slot $t$. Let $u(t)\in\mathcal U=\{1,\ldots,U\}$ denote the operating mode of the source at slot $t$. Given $X(t)=i$ and $u(t)=u$, the source evolves according to a
controlled Markov chain with transition probabilities
\begin{equation}
    \Pr\big(X(t+1)=j \mid X(t)=i,u(t)=u\big)
    = p_{ij}^{u},
    \label{eq:controlled_source_transition}
\end{equation}
where $i,j\in\mathcal X$ and $u\in\mathcal U$. Hence, each operating mode $u$ induces a transition matrix
$\mathbf P^{u}=[p_{ij}^{u}]_{i,j\in\mathcal X}$. This model captures systems in which the receiver-side command changes the operating mode of the monitored process, e.g., its speed, load, cooling level, or
safety mode.


\textbf{{Status Update}}:
Let $r(t)\in\{0,1\}$ denote the request decision at slot $t$, where $r(t)=1$ indicates that the destination requests an update about source state, and $r(t)=0$ otherwise. Let $o(t)\in\mathcal U=\{1,\ldots,U\}$ denote the command selected at slot $t$.
At the beginning of each slot, the destination decides whether to request a fresh status update from the source and which command $o(t)$ should be applied to the source process. The action is denoted by $a(t)$ and belongs to
\begin{equation}
    \mathcal A=\{(0,0)\}\cup\{(r,o):r\in\{0,1\},\ o\in\mathcal U\},
    \label{eq:action_space_system}
\end{equation}
where $a(t)=(0,0)$ means that the destination is idle, $a(t)=(0,o)$ means that only the command is sent, and $a(t)=(1,o)$ means that the command is sent together with a request for a status update. The command and request are sent through an error-prone command channel. Let
\(\theta(t)\in\{0,1\}\) denote the command-channel outcome, where \(\theta(t)=1\) indicates that the action packet is received at the source and \(\theta(t)=0\) indicates that it is lost. We denote the probability of successful action reception by $p_{\rm a}$, i.e., $\Pr\big(\theta(t)=1\mid a(t)\neq (0,0)\big)=p_{\rm a}$. If the command is successfully received, the source switches to mode \(o(t)\) before the transition from \(X(t)\) to \(X(t+1)\). Otherwise, it retains its current operating mode.

Upon receiving a request, the transmitter sends a status update to the destination over an error-prone wireless channel. We denote the probability of successful update transmission by $p_{\rm s}$. Let $\gamma(t)\in\{0,1\}$ denote the update outcome, where $\gamma(t)=1$
indicates successful reception, while $\gamma(t)=0$ corresponds to either an unsuccessful transmission or no transmission. Hence,
\[
\Pr\big(\gamma(t)=1\mid r(t)=1,\theta(t)=1\big)=p_{\rm s},
\]
and $\Pr\big(\gamma(t)=1\mid r(t)=0\big)=0$. Let $Y(t)$ denote the
information received at the destination at slot $t$, given by
\begin{equation}
    Y(t)=
    \begin{cases}
    X(t), & r(t)=1,\ \gamma(t)=1,\\
    0, & \text{otherwise}.
    \end{cases}
    \label{eq:pull_reception}
\end{equation}
\textbf{Estimation}: At the beginning of slot $t$, before taking action $a(t)$, the destination maintains a probability distribution over the source state. Let $b(t)=[b_1(t),\ldots,b_N(t)]$, where
\begin{equation}
b_i(t)=\Pr\!\left(X(t)=i\mid I(t)\right), \qquad i\in\mathcal{X},
\end{equation}
and $I(t)$ denotes the information available at the destination at the beginning of slot $t$. The source-state estimate is then obtained as
\begin{equation}
\hat{X}(t)\in\arg\max_{i\in\mathcal{X}} b_i(t).
\end{equation}
After action $a(t)$ is taken and observation $Y(t)$ is obtained, the destination updates its information state and forms the belief and estimate for slot $t+1$. The corresponding update rules are provided in Section~\ref{bmdpp}.

\textbf{Operating Mode}: We assume that the operating mode is determined by the destination's current information. Let
\begin{equation}
    u^\star(t)=\phi\big(\hat{X}(t)\big)
\end{equation}
denote the desired operating mode, where \(\phi\) maps the destination's current estimate to an operating mode. This function captures rules such as switching the source to a safer, faster, or lower-power mode when the current estimate indicates that such a mode is desirable. In general, $\phi(\cdot)$ represents a controller-side decision rule whose design may reflect the tracking and control objectives as well as additional information available at the sink. Consequently, the desired operating mode may not be reproducible locally at the source.\footnote{Although the source observes its local state, it may not have access to the information available at the sink that is required to make the same control decision. Local autonomous mode selection would therefore correspond to a different control architecture.} In this paper, we keep $\phi(\cdot)$ generic and adopt a simple time-invariant rule for numerical evaluation.

\subsection{Problem Formulation}
Our main goal is to minimize the average tracking error while keeping the source in an operating mode that is suitable for the destination's current estimate. This objective is considered subject to a constraint on the average number of status-update transmissions. The transmission constraint represents a limitation on the utilization of radio resources over the wireless update channel. The solution to the problem provides a policy that determines, at each slot $t$, whether the destination requests a fresh status update and which command is applied to the source process. The decision is made based on the information available at the destination, including the probability distribution $b(t)$ over the source states and the current estimate $\hat X(t)$.

The distortion between the source state and its estimate is measured by a
generic bounded distortion function
$D:\mathcal X\times\mathcal X\rightarrow \mathbb{R}^{+}$, i.e.,
$|D(\cdot)|<\infty$. For instance, the distortion function can represent
the error indicator, i.e.,
$D\big(X(t),\hat X(t)\big)=\mathbbm{1}_{\{X(t)\neq \hat X(t)\}}$,
or the absolute value of the estimation error, i.e.,
$D\big(X(t),\hat X(t)\big)=|X(t)-\hat X(t)|$.
The expected long-term time-average distortion is denoted by $\bar D$ and
defined as
\begin{align}\label{O1}
    \bar D =
    \underset{T\rightarrow \infty}{\limsup}
    \frac{1}{T}\sum_{t=1}^{T}
    \mathbb{E}\Big\{D\big(X(t),\hat X(t)\big)\Big\},
\end{align}
where $\mathbb{E}\{\cdot\}$ is the expectation with respect to the
randomness of the system, including the source evolution, the update
channel outcome, and the decisions induced by the policy.

If the source does not operate in the desired mode, the system incurs a mode-mismatch penalty. We define
\begin{equation}
    M(t)=\mathbf{1}_{\{u(t)\neq u^\star(t)\}},
\end{equation}
and the corresponding long-term average penalty as
\begin{align}\label{O2}
    \bar M =
    \underset{T\rightarrow \infty}{\limsup}
    \frac{1}{T}\sum_{t=1}^{T}
    \mathbb{E}\big\{M(t)\big\}.
\end{align}
Thus, the objective combines estimation accuracy and the ability to keep the controlled source in the mode prescribed by the current estimate.

Let $\tau(t)$ denote the status-update transmission cost at slot $t$,
defined as
\begin{equation}
    \tau(t)=r(t)\theta(t).
    \label{eq:update_cost}
\end{equation}
Hence, a status-update transmission occurs only when the sink requests
an update and the action packet is successfully received at the source.
Therefore, a command-only action $a(t)=(0,o)$ does not consume
update-channel resources, while $a(t)=(1,o)$ consumes update-channel
resources only if the request is received by the transmitter.
The average communication cost is denoted by
$\bar \tau$ and defined as
\begin{align}\label{C1}
    \bar \tau =
    \underset{T\rightarrow \infty}{\limsup}
    \frac{1}{T}\sum_{t=1}^{T}\mathbb{E}\big\{\tau(t)\big\}.
\end{align}

Then, the considered problem can be formulated as the following stochastic
control problem:
\begin{subequations}\label{pmain}
\begin{alignat}{2}
\displaystyle\amin_{\{a(t)\}_{t=1,2,\ldots}} \quad & \bar D+\beta\bar M\\
\mbox{subject to} \quad & \bar \tau\leq \tau^{\mathrm{max}}\label{p1:1}\\
& a(t)\in\mathcal A,\quad \forall t.
\label{p1:2}
\end{alignat}
\end{subequations}
where $\beta\geq0$ controls the weight of the mode-mismatch penalty, and $\tau^{\mathrm{max}}$ is the maximum allowed average number of status-update transmissions. Inequality \eqref{p1:1} represents the average status-update transmission constraint.

\section{Stationary Randomized Policy}

In this section, we propose a stationary randomized policy to
solve problem~\eqref{pmain}. Due to the error-prone status-update and
command channels, the destination does not have perfect
knowledge of the source state. Moreover, the command selected
by the destination may not be applied at the source. Therefore,
the system is modeled as a constrained partially observable
Markov decision process (C-POMDP), which is then cast as a
constrained belief-MDP (C-belief-MDP). Finally, we use
Lagrangian relaxation, the relative value iteration algorithm
(RVIA), and bisection search to obtain the stationary randomized
policy.

\subsection{C-POMDP Formulation}\label{pomdpsec}

A C-POMDP consists of five elements: 1) states, 2) actions, 3) observations, 4) two immediate costs, one associated with the objective and the other with the constraint, and 5) state transition probabilities, which are defined next.

\textit{States:} Let $s(t)=\big(X(t),u(t),Y(t-1),\hat{X}(t)\big)\in \mathcal{S}$ denote the system state at slot \(t\).

\textit{Actions:} The action at slot \(t\) is
$a(t)\in \mathcal{A}$, where $\mathcal{A}$ is the action space given in \eqref{eq:action_space_system}. The command-only action $(0,o)$ is included because the constraint counts only status-update transmissions; hence, the destination can change the source mode without requesting a fresh update.

\textit{Observations:} Let $\omega(t)$ denote the observation at slot $t$,
including the previously received update and the source-state estimate at the
destination, i.e., $\omega(t)=(Y(t-1),\hat{X}(t))$. In general, the observation
function is defined as the probability distribution of the current observation
given the current state and previous action \cite[Chapter 7]{mdpai}. Since, in
the considered model, the observation is a deterministic component of the
state, the observation function is given as
\begin{align}
\Pr\big(\omega\mid s(t),a(t-1)\big)
=
\mathbbm{1}_{\{\omega=(Y(t-1),\hat{X}(t))\}} .
\end{align}

\textit{Costs:} The C-POMDP has two cost functions. The
objective cost combines the tracking distortion and the
mode-mismatch penalty. Let $u^{\star}(t)$ denote the desired
operating mode selected according to the current information
at the destination. The objective cost is defined as
\[
c(s(t),a(t))
=
D\big(X(t),\hat X(t)\big)
+
\beta \mathbf{1}_{\{u(t)\neq u^{\star}(t)\}},
\]
where $\beta\geq 0$ controls the relative importance of the
mode-mismatch penalty. The constraint cost is the status-update transmission cost, defined as
\[
g(s(t),a(t),\theta(t))=\tau(t).
\]

\textit{State transition probabilities:} Let $\mathcal{P}_{ss'a}$ denote the state transition probability defined as $\Pr(s'=s(t+1)\mid s=s(t), a=a(t))$. Let us denote $s=(X,u,Y_{-1},\hat{X})$ and $s'=(X',u',Y_{-1}',\hat{X}')$. The state transition probabilities are given as
\begin{equation}
\mathcal{P}_{ss'a}=
\begin{cases}
p^u_{XX'},
& a=(0,0),\ s'=(X',u,0,\hat{X}'),\\
p^u_{XX'}(1-p_{\rm a}),
& a=(0,o),\ s'=(X',u,0,\hat{X}'),\\
p^o_{XX'}p_{\rm a},
& a=(0,o),\ s'=(X',o,0,\hat{X}'),\\
p^u_{XX'}(1-p_{\rm a}),
& a=(1,o),\ s'=(X',u,0,\hat{X}'),\\
p^o_{XX'}p_{\rm a}(1-p_{\rm s}),
& a=(1,o),\ s'=(X',o,0,\hat{X}'),\\
p^o_{XX'}p_{\rm a}p_{\rm s},
& a=(1,o),\ s'=(X',o,X,\hat{X}'),\\
0,
& \text{otherwise.}
\end{cases}
\label{eq:state_transition}
\end{equation}
Note that $o\neq u$, $\hat{X}'$ is a function of $\hat{X}$, the source state operating mode, and the received update at the previous slot $Y(t-1)$, whose effect is already taken into account for state transition probabilities; therefore
\[
\Pr(X',u',Y_{-1},\hat{X}'\mid s,a)
=
\Pr(X',u',Y_{-1}\mid s,a).
\]

\subsection{Constrained Belief-MDP Problem}\label{bmdpp}
Due to the pull-based nature of the system and the error-prone command and status-update channels, the source state and the operating mode of the source are only partially observable at the destination. Consequently, only the observable part of the state, i.e., the received update and the current estimate, is accessible for decision-making. This incomplete state information poses challenges for optimal scheduling and command selection. To address this information insufficiency, we utilize the notion of \textit{belief} \cite[Chapter 7]{mdpai} and cast the C-POMDP defined in Section~\ref{pomdpsec} as a C-belief-MDP. To this end, we define state-like quantities, referred to as belief-states, that retain the Markov property and capture all information necessary for decision-making. The belief-state consists of the observable component of the state and the belief about the partially observable components \(\{X(t),u(t)\}\).

Let $\mathcal{I}^{c}(t)$ denote the complete information state available at the beginning of slot $t$, which consists of: 1) the initial probability distribution over the states, 2) the history of observations up to slot $t-1$, i.e., $\{Y(1),\ldots,Y(t-1)\}$, and 3) the history of past actions, i.e., $\{a(1),\ldots,a(t-1)\}$. Given \(I^{\mathrm{c}}(t)\), the destination can form the conditional distribution of any random variable of interest. The process \(I^{\mathrm{c}}(t)\) is Markovian, but its dimension grows with \(t\), which makes dynamic optimization intractable. To achieve tractability, we seek a \textit{sufficient information state} \(I(t)\) such that, for all \(t\),
\begin{align}
&\Pr(s(t+1)\mid I(t),a(t))
=\Pr(s(t+1)\mid I^{\mathrm{c}}(t),a(t)),\\
&\Pr(Y(t),\hat{X}(t+1)\mid I(t),a(t))
=\notag\\&\qquad
\Pr(Y(t),\hat{X}(t+1)\mid I^c(t),a(t)),
\end{align}
and $I(t+1)$ can be updated recursively from
$(I(t),a(t),Y(t),\hat{X}(t+1))$. Such a state summarizes all past information relevant for decision-making.

In a POMDP, the posterior probability distribution of the partially observable state components, called the \emph{belief}, satisfies the above properties and thus serves as a sufficient information state. In the considered system, both the source state and the operating mode may be unknown at the destination due to the error-prone command and status-update channels. Moreover, since the source-state transition depends on the operating mode, the uncertainties about \(X(t)\) and \(u(t)\) must be represented jointly. Accordingly, we define the joint belief as
\begin{equation}
\boldsymbol{\rho}(t)
=\big[\rho_{i,v}(t)\big]_{i\in\mathcal{X},\,v\in\mathcal{U}},
\end{equation}
where
\begin{equation}
\rho_{i,v}(t)
=\Pr\big(X(t)=i,u(t)=v\mid I^{\mathrm{c}}(t)\big),
\quad i\in\mathcal{X},\;v\in\mathcal{U}.
\end{equation}
The corresponding marginal belief about the source state is
\begin{equation}
\boldsymbol{\rho}_{\mathrm{x}}(t)
=[\rho_{\mathrm{x},1}(t),\dots,\rho_{\mathrm{x},N}(t)],
\end{equation}
where
\begin{equation}
\rho_{\mathrm{x},i}(t)
=\sum_{v\in\mathcal{U}}\rho_{i,v}(t),
\quad i\in\mathcal{X}.
\end{equation}
Similarly, the marginal belief about the operating mode is
\begin{equation}
\boldsymbol{\rho}_{\mathrm{u}}(t)
=[\rho_{\mathrm{u},1}(t),\dots,\rho_{\mathrm{u},U}(t)],
\end{equation}
where
\begin{equation}
\rho_{\mathrm{u},v}(t)
=\sum_{i\in\mathcal{X}}\rho_{i,v}(t),
\quad v\in\mathcal{U}.
\end{equation}
Accordingly, the estimate at the destination is given by
\begin{equation}
\hat X(t)\in
\arg\max_{i\in\mathcal{X}}\rho_{\mathrm{x},i}(t).
\end{equation}
Below, we derive the joint-belief update for the possible cases defined by the taken action and the received observation. The marginal beliefs are then obtained directly from the updated joint belief.

\textit{Case 1: \(a(t)=(0,0)\) and \(Y(t)=0\).}
In this case, the destination stays idle. Hence, no action packet is sent through the command channel and no status update is received. Therefore, the operating mode remains unchanged, while the source evolves according to the current operating mode. The joint-belief update is
\begin{align}
&\rho_{j,v}(t+1) =\nonumber\\
&\Pr\Big(X(t+1)=j,u(t+1)=v \mid I^{\mathrm{c}}(t),\nonumber\\
&
 a(t)=(0,0),Y(t)=0\Big).
\end{align}
Since \(u(t+1)=u(t)\), by conditioning on the possible value of \(X(t)\), we obtain
\begin{align}\label{jointcase1}
\rho_{j,v}(t+1)
&=\sum_{i\in\mathcal{X}}
\Pr\big(X(t)=i,u(t)=v\mid I^{\mathrm{c}}(t)\big)p^v_{ij}\nonumber\\
&=\sum_{i\in\mathcal{X}}\rho_{i,v}(t)p^v_{ij},
\quad j\in\mathcal{X},\;v\in\mathcal{U}.
\end{align}
The marginal belief about the source state is therefore
\begin{align}
\rho_{\mathrm{x},j}(t+1)
&=\sum_{v\in\mathcal{U}}\rho_{j,v}(t+1)\nonumber\\
&=\sum_{v\in\mathcal{U}}\sum_{i\in\mathcal{X}}
\rho_{i,v}(t)p^v_{ij},
\quad j\in\mathcal{X},
\end{align}
while the marginal belief about the operating mode is
\begin{align}
\rho_{\mathrm{u},v}(t+1)
&=\sum_{j\in\mathcal{X}}\rho_{j,v}(t+1)\nonumber\\
&=\sum_{i\in\mathcal{X}}\rho_{i,v}(t)
\sum_{j\in\mathcal{X}}p^v_{ij}\nonumber\\
&=\rho_{\mathrm{u},v}(t),
\quad v\in\mathcal{U}.
\end{align}

\textit{Case 2: \(a(t)=(0,o(t))\) and \(Y(t)=0\).}
In this case, the destination sends a command without requesting a status update. Therefore, no update can be received, but the command packet may or may not be received at the source. If the action packet is received, the operating mode becomes \(o(t)\). Otherwise, the previous operating mode remains active. The joint-belief update is
\begin{align}
&\rho_{j,v}(t+1) \nonumber\\
&=\Pr\big(X(t+1)=j,u(t+1)=v \mid I^{\mathrm{c}}(t),
 a(t)=(0,o(t))\big).
\end{align}
By conditioning on the command-channel outcome \(\theta(t)\),
\begin{align}\label{jointcase2total}
&\rho_{j,v}(t+1)
=\notag\\&\Pr\big(X(t+1)=j,u(t+1)=v \mid I^{\mathrm{c}}(t),
 a(t),\theta(t)=0\big)\nonumber\\
&\quad\times\Pr\big(\theta(t)=0\mid a(t)=(0,o(t))\big)\nonumber\\
&\quad+\Pr\big(X(t+1)=j,u(t+1)=v \mid I^{\mathrm{c}}(t),
 a(t),\theta(t)=1\big)\nonumber\\
&\quad\times\Pr\big(\theta(t)=1\mid a(t)=(0,o(t))\big).
\end{align}
If \(\theta(t)=0\), the command packet is lost, the previous operating mode remains active, and the source evolves according to that mode. Hence,
\begin{align}\label{jointcase2theta0}
&\Pr\big(X(t+1)=j,u(t+1)=v \mid I^{\mathrm{c}}(t),
 a(t),\theta(t)=0\big) \nonumber\\
&\qquad=\sum_{i\in\mathcal{X}}\rho_{i,v}(t)p^v_{ij}.
\end{align}
If \(\theta(t)=1\), the command packet is received, the operating mode becomes \(o(t)\), and the source evolves according to \(P^{o(t)}\). Since the command-channel outcome does not reveal the source state,
\begin{align}\label{jointcase2theta1}
&\Pr\big(X(t+1)=j,u(t+1)=v \mid I^{\mathrm{c}}(t),
 a(t),\theta(t)=1\big) \nonumber\\
&\qquad=\mathbbm{1}_{\{v=o(t)\}}
\sum_{i\in\mathcal{X}}\rho_{\mathrm{x},i}(t)p^{o(t)}_{ij}.
\end{align}
Since \(\Pr(\theta(t)=1\mid a(t)\neq(0,0))=p_{\rm a}\), substituting \eqref{jointcase2theta0} and \eqref{jointcase2theta1} into \eqref{jointcase2total} gives
\begin{align}\label{jointcase2}
\rho_{j,v}(t+1)
&=(1-p_{\rm a})
\sum_{i\in\mathcal{X}}\rho_{i,v}(t)p^v_{ij}\nonumber\\
&\quad+p_{\rm a}\mathbbm{1}_{\{v=o(t)\}}
\sum_{i\in\mathcal{X}}\rho_{\mathrm{x},i}(t)p^{o(t)}_{ij}.
\end{align}
The marginal beliefs are consequently
\begin{align}
\rho_{\mathrm{x},j}(t+1)
&=(1-p_{\rm a})
\sum_{v\in\mathcal{U}}\sum_{i\in\mathcal{X}}
\rho_{i,v}(t)p^v_{ij}\nonumber\\
&\quad+p_{\rm a}
\sum_{i\in\mathcal{X}}\rho_{\mathrm{x},i}(t)p^{o(t)}_{ij},
\end{align}
and
\begin{align}
\rho_{\mathrm{u},v}(t+1)
&=(1-p_{\rm a})\rho_{\mathrm{u},v}(t)
+p_{\rm a}\mathbbm{1}_{\{v=o(t)\}}.
\end{align}

\textit{Case 3: \(a(t)=(1,o(t))\) and \(Y(t)=0\).}
In this case, the destination sends an action packet requesting a status update and selecting command \(o(t)\), but no update is received. This event occurs either because the action packet is lost, or because the action packet is received but the status update is not successfully delivered. Therefore, before updating the joint belief, we first determine the posterior probabilities of the two possible command-channel outcomes conditioned on \(Y(t)=0\).

The conditional probability \(\Pr(\theta(t)=0\mid a(t)=(1,o(t)),Y(t)=0)\) is derived as follows:
\begin{align}\label{buptheta0}
&\Pr\big(\theta(t)=0\mid a(t)=(1,o(t)),Y(t)=0\big) \notag\\
&=\frac{\Pr\big(\theta(t)=0,Y(t)=0\mid a(t)=(1,o(t))\big)}
{\Pr\big(Y(t)=0\mid a(t)=(1,o(t))\big)}\notag\\
&\overset{(a)}{=}
\frac{\Pr\big(\theta(t)=0\mid a(t)=(1,o(t))\big)}
{\Pr\big(Y(t)=0\mid a(t)=(1,o(t))\big)}\notag\\
&\overset{(b)}{=}
\frac{1-p_{\rm a}}
{\Pr\big(Y(t)=0\mid a(t)=(1,o(t))\big)}\notag\\
&\overset{(c)}{=}\frac{1-p_{\rm a}}{1-p_{\rm a}p_{\rm s}},
\end{align}
where \((a)\) follows from the fact that if the action packet is not delivered, i.e., \(\theta(t)=0\), no status update can be received; \((b)\) follows from the command-delivery failure probability \(1-p_{\rm a}\); and \((c)\) follows from
\begin{align}
&\Pr\big(Y(t)=0\mid a(t)=(1,o(t))\big)
\nonumber\\
&=1-\Pr\big(Y(t)\neq0\mid a(t)=(1,o(t))\big)\nonumber\\
&=1-p_{\rm a}p_{\rm s}.
\end{align}
Similarly, the conditional probability \(\Pr(\theta(t)=1\mid a(t)=(1,o(t)),Y(t)=0)\) is derived as
\begin{align}\label{buptheta1}
&\Pr\big(\theta(t)=1\mid a(t)=(1,o(t)),Y(t)=0\big) \notag\\
&=\frac{\Pr\big(\theta(t)=1,Y(t)=0\mid a(t)=(1,o(t))\big)}
{\Pr\big(Y(t)=0\mid a(t)=(1,o(t))\big)}\notag\\
&\overset{(d)}{=}
\frac{p_{\rm a}(1-p_{\rm s})}
{\Pr\big(Y(t)=0\mid a(t)=(1,o(t))\big)}\notag\\
&\overset{(e)}{=}\frac{p_{\rm a}(1-p_{\rm s})}{1-p_{\rm a}p_{\rm s}},
\end{align}
where \((d)\) follows from
\begin{equation}
\Pr\big(\theta(t)=1,Y(t)=0\mid a(t)=(1,o(t))\big)
=p_{\rm a}(1-p_{\rm s}),
\end{equation}
and \((e)\) follows from \((c)\) in \eqref{buptheta0}.

The joint-belief update is
\begin{align}
&\rho_{j,v}(t+1) \nonumber\\
&=\Pr\big(X(t+1)=j,u(t+1)=v \mid I^{\mathrm{c}}(t),
 a(t)=(1,o(t)),Y(t)=0\big).
\end{align}
By conditioning on \(\theta(t)\),
\begin{align}\label{jointcase3total}
&\rho_{j,v}(t+1)=
\nonumber\\
&\Pr\big(X(t+1)=j,u(t+1)=v \mid I^{\mathrm{c}}(t),
 a(t),Y(t)=0,\theta(t)=0\big)\nonumber\\
&\quad\times\Pr\big(\theta(t)=0\mid a(t)=(1,o(t)),Y(t)=0\big)\nonumber\\
&\quad+\Pr\big(X(t+1)=j,u(t+1)=v \mid I^{\mathrm{c}}(t),
 a(t),Y(t)=0,\theta(t)=1\big)\nonumber\\
&\quad\times\Pr\big(\theta(t)=1\mid a(t)=(1,o(t)),Y(t)=0\big).
\end{align}
If \(\theta(t)=0\), the action packet is lost, the previous operating mode remains active, and the source evolves according to that mode. Hence,
\begin{align}\label{jointcase3theta0}
&\Pr\big(X(t+1)=j,u(t+1)=v \mid I^{\mathrm{c}}(t),
 a(t),Y(t)=0,\theta(t)=0\big) \nonumber\\
&\qquad=\sum_{i\in\mathcal{X}}\rho_{i,v}(t)p^v_{ij}.
\end{align}
If \(\theta(t)=1\), the operating mode becomes \(o(t)\), but the status update is lost. Since an unsuccessful status-update transmission does not reveal the source state,
\begin{align}\label{jointcase3theta1}
&\Pr\big(X(t+1)=j,u(t+1)=v \mid I^{\mathrm{c}}(t),
 a(t),Y(t)=0,\theta(t)=1\big) \nonumber\\
&\qquad=\mathbbm{1}_{\{v=o(t)\}}
\sum_{i\in\mathcal{X}}\rho_{\mathrm{x},i}(t)p^{o(t)}_{ij}.
\end{align}
Substituting \eqref{buptheta0}, \eqref{buptheta1}, \eqref{jointcase3theta0}, and \eqref{jointcase3theta1} into \eqref{jointcase3total}, we obtain
\begin{align}\label{jointcase3}
\rho_{j,v}(t+1)
&=\frac{1-p_{\rm a}}{1-p_{\rm a}p_{\rm s}}
\sum_{i\in\mathcal{X}}\rho_{i,v}(t)p^v_{ij}\nonumber\\
&\quad+\frac{p_{\rm a}(1-p_{\rm s})}{1-p_{\rm a}p_{\rm s}}
\mathbbm{1}_{\{v=o(t)\}}
\sum_{i\in\mathcal{X}}\rho_{\mathrm{x},i}(t)p^{o(t)}_{ij}.
\end{align}
The marginal beliefs are consequently
\begin{align}
\rho_{\mathrm{x},j}(t+1)
&=\frac{1-p_{\rm a}}{1-p_{\rm a}p_{\rm s}}
\sum_{v\in\mathcal{U}}\sum_{i\in\mathcal{X}}
\rho_{i,v}(t)p^v_{ij}\nonumber\\
&\quad+\frac{p_{\rm a}(1-p_{\rm s})}{1-p_{\rm a}p_{\rm s}}
\sum_{i\in\mathcal{X}}\rho_{\mathrm{x},i}(t)p^{o(t)}_{ij},
\end{align}
and
\begin{align}
\rho_{\mathrm{u},v}(t+1)
&=\frac{1-p_{\rm a}}{1-p_{\rm a}p_{\rm s}}
\rho_{\mathrm{u},v}(t)\nonumber\\
&\quad+\frac{p_{\rm a}(1-p_{\rm s})}{1-p_{\rm a}p_{\rm s}}
\mathbbm{1}_{\{v=o(t)\}}.
\end{align}

\textit{Case 4: \(a(t)=(1,o(t))\) and \(Y(t)=x\).}
In this case, the destination receives a status update containing the current source state \(X(t)=x\). Therefore, the action packet has been successfully received at the source and the status-update packet has been successfully delivered to the destination. Hence, the operating mode becomes \(o(t)\), and the uncertainty about the current source state is removed. The joint-belief update is
\begin{align}
&\rho_{j,v}(t+1) \nonumber\\
&=\Pr\big(X(t+1)=j,u(t+1)=v \mid
 a(t)=(1,o(t)),Y(t)=x\big).
\end{align}
Since \(Y(t)=x\) implies that \(X(t)=x\) and that the action packet has been successfully received, the applied operating mode is \(o(t)\). Therefore,
\begin{equation}\label{jointcase4}
\rho_{j,v}(t+1)
=\mathbbm{1}_{\{v=o(t)\}}p^{o(t)}_{xj},
\quad j\in\mathcal{X},\;v\in\mathcal{U}.
\end{equation}
The corresponding marginal beliefs are
\begin{equation}
\rho_{\mathrm{x},j}(t+1)=p^{o(t)}_{xj},
\quad j\in\mathcal{X},
\end{equation}
and
\begin{equation}
\rho_{\mathrm{u},v}(t+1)=\mathbbm{1}_{\{v=o(t)\}},
\quad v\in\mathcal{U}.
\end{equation}

Given the joint belief, the belief-MDP is defined as follows:

\textit{States:} Let \(b(t)\) denote the belief-state at slot \(t\), and let \(\mathcal{B}\) denote the belief-state space. Since both the source state and the operating mode may be unknown at the destination, the belief-state is defined as
\begin{equation}
    b(t)=\boldsymbol{\rho}(t).
\end{equation}
where \(\boldsymbol{\rho}(t)=\big[\rho_{i,v}(t)\big]_{i\in\mathcal{X},\,v\in\mathcal{U}}\) is the joint belief. The marginal beliefs \(\boldsymbol{\rho}_{\mathrm{x}}(t)\) and \(\boldsymbol{\rho}_{\mathrm{u}}(t)\) are obtained directly from \(\boldsymbol{\rho}(t)\). The source-state and operating-mode marginal beliefs are obtained from $\boldsymbol{\rho}(t)$ according to (21) and (23), respectively. Consequently, the estimate $\hat X(t)$ and the desired operating mode $u^\star(t)=\phi(\hat X(t))$ are also determined by the joint belief and do not need to be included separately in the belief-state.

\textit{Action:} The action space of the belief-MDP is the same as that of the C-POMDP, i.e., \(\mathcal{A}\).

\textit{Costs:} For a belief-state \(b\in\mathcal{B}\) and action \(a\in\mathcal{A}\), the objective cost of the belief-MDP is the expected C-POMDP objective cost, given by
\begin{equation}
C(b,a)=
\mathbb{E}\big[c(s(t),a(t))\mid b(t)=b,a(t)=a\big].
\end{equation}
For a belief-state \(b\in\mathcal{B}\) and action \(a=(r,o)\in\mathcal{A}\), the constraint cost of the belief-MDP is
\begin{equation}
G(b,a)=
\mathbb{E}\big[g(s(t),a(t),\theta(t))\mid b(t)=b,a(t)=a\big].
\end{equation}
Since \(g(s(t),a(t),\theta(t))=r(t)\theta(t)\) and \(\Pr(\theta(t)=1\mid a(t)\neq(0,0))=p_{\rm a}\), we have
\begin{equation}
G(b,a)=
\begin{cases}
p_{\rm a}, & a=(1,o),\\
0, & a=(0,o)\ \text{or}\ a=(0,0).
\end{cases}
\end{equation}

\textit{Belief-state transition probabilities:}
Let \(P(b'|b,a)\) denote the transition probability of the belief-MDP from belief-state \(b\) to belief-state \(b'\) under action \(a\). The next belief-state is obtained deterministically from the current belief-state, the selected action, and the received observation according to the joint-belief update equations in Cases 1--4. Hence, the randomness in \(P(b'|b,a)\) comes only from the observation.

For $b'=\rho'$, the belief-state transition probabilities are given by
\begin{align}
&P(b'|b,a)=\notag\\[-1mm]
&\begin{cases}
1, & a=(0,0),\;Y'=0,\;b'\text{ derived by Case 1},\\
1, & a=(0,o),\;Y'=0,\;b'\text{ derived by Case 2},\\
1-p_{\rm a}p_{\rm s},
& a=(1,o),\;Y'=0,\;b'\text{ derived by Case 3},\\
p_{\rm a}p_{\rm s}\rho_{\mathrm{x},x},
& a=(1,o),\;Y'=x,\;b'\text{ derived by Case 4},\\
0, & \text{otherwise}.
\end{cases}
\end{align}

Hence, the C-belief-MDP problem is formulated as
\begin{align}
\min_{\pi}\quad
&\limsup_{T\rightarrow\infty}\frac{1}{T}
\sum_{t=1}^{T}\mathbb{E}_{\pi}
\big[C(b(t),a(t))\big]\nonumber\\
\text{s.t.}\quad
&\limsup_{T\rightarrow\infty}\frac{1}{T}
\sum_{t=1}^{T}\mathbb{E}_{\pi}
\big[G(b(t),a(t))\big]
\leq\tau^{\max}.
\end{align}

\subsection{Finite-State Approximation}\label{III-C}

The joint-belief space is continuous, which makes solving the C-belief-MDP directly by dynamic programming intractable. Rather than discretizing the entire joint-belief simplex, we construct a finite approximation from beliefs generated by the actual system dynamics. The construction uses a Euclidean tolerance $\epsilon>0$ to represent sufficiently close reachable beliefs by a common finite state.

First, consider a successful status update. If the source state $X(t)=x$ is successfully observed and operating mode $o$ is successfully applied, the next joint belief is
\begin{equation}
    \rho^{x,o}_{j,v}
    =
    \mathbf{1}_{\{v=o\}}p^{o}_{xj},
    \qquad
    j\in\mathcal X,\;v\in\mathcal U.
\end{equation}
We refer to these beliefs as the post-update reset beliefs and define
\begin{equation}
    \mathcal B_{\rm r}
    =
    \left\{
        \boldsymbol{\rho}^{x,o}:
        x\in\mathcal X,\;
        o\in\mathcal U
    \right\}.
\end{equation}
The initial finite set is
\begin{equation}
    \widetilde{\mathcal B}_{\epsilon}^{(0)}
    =
    \{\boldsymbol{\rho}(1)\}
    \cup
    \mathcal B_{\rm r},
\end{equation}
where $\boldsymbol{\rho}(1)$ is the initial joint belief. The initial belief and the distinct post-update reset beliefs are retained exactly.

Let $T(\boldsymbol{\rho},a,y)$ denote the exact joint-belief update corresponding to belief $\boldsymbol{\rho}$, action $a$, and observation $y$, according to Cases 1--4. Starting from $\widetilde{\mathcal B}_{\epsilon}^{(0)}$, every stored belief is expanded under all actions and all positive-probability observations. For an exact successor
\begin{equation}
    \boldsymbol{\rho}'
    =
    T(\boldsymbol{\rho},a,y),
\end{equation}
we compute its Euclidean distance to the current finite set. If
\begin{equation}
    \min_{\widetilde{\boldsymbol{\rho}}
    \in\widetilde{\mathcal B}_{\epsilon}}
    \left\|
        \boldsymbol{\rho}'
        -
        \widetilde{\boldsymbol{\rho}}
    \right\|_2
    \leq \epsilon,
\end{equation}
the successor is represented by its nearest stored belief. Otherwise, $\boldsymbol{\rho}'$ is added to the finite set as a new full-precision representative and is subsequently expanded in the same manner. This procedure continues until no additional belief is introduced. Consequently, the resulting finite set $\widetilde{\mathcal B}_{\epsilon}$ satisfies
\begin{equation}\label{eq:epsilon_closure}
    \min_{\widetilde{\boldsymbol{\rho}}'
    \in\widetilde{\mathcal B}_{\epsilon}}
    \left\|
        T(\widetilde{\boldsymbol{\rho}},a,y)
        -
        \widetilde{\boldsymbol{\rho}}'
    \right\|_2
    \leq \epsilon
\end{equation}
for every $\widetilde{\boldsymbol{\rho}}\in\widetilde{\mathcal B}_{\epsilon}$, $a\in\mathcal A$, and observation $y$ having positive probability. Thus, unlike a depth-limited reachable-set construction, the approximation is recursively closed under all admissible belief transitions up to the prescribed Euclidean tolerance.

For any belief $\boldsymbol{\rho}$, define the nearest-representative mapping
\begin{equation}
    \Pi_{\epsilon}(\boldsymbol{\rho})
    \in
    \arg\min_{\widetilde{\boldsymbol{\rho}}
    \in\widetilde{\mathcal B}_{\epsilon}}
    \left\|
        \boldsymbol{\rho}
        -
        \widetilde{\boldsymbol{\rho}}
    \right\|_2.
\end{equation}
The full-precision stored beliefs are used as the finite states; the Euclidean tolerance is employed only to determine whether a newly generated successor requires a new representative. After the finite set has been closed, every exact successor is mapped to its nearest stored representative according to $\Pi_{\epsilon}(\cdot)$.

The transition probabilities of the resulting finite belief-MDP are therefore
\begin{equation}\label{eq:epsilon_finite_transition}
\widetilde P_{\epsilon}
\big(
\widetilde{\boldsymbol{\rho}}'
\mid
\widetilde{\boldsymbol{\rho}},a
\big)
=
\sum_y
\Pr
\big(
y\mid\widetilde{\boldsymbol{\rho}},a
\big)
\mathbf{1}
\left\{
\Pi_{\epsilon}
\left(
T(\widetilde{\boldsymbol{\rho}},a,y)
\right)
=
\widetilde{\boldsymbol{\rho}}'
\right\}.
\end{equation}
The observation probabilities in \eqref{eq:epsilon_finite_transition} are those of the original belief process; only the representation of the successor belief is approximated. By construction, the Euclidean error of every such one-step successor representation is at most $\epsilon$.

The stage objective associated with a finite belief-state $\widetilde{\boldsymbol{\rho}}$ is evaluated directly from its full-precision representative as
\begin{equation}
    C(\widetilde{\boldsymbol{\rho}})
    =
    \sum_{i\in\mathcal X}
    \widetilde{\rho}_{{\rm x},i}
    D(i,\hat X)
    +
    \beta
    \left(
        1-
        \widetilde{\rho}_{{\rm u},\phi(\hat X)}
    \right),
\end{equation}
where
\begin{equation}
    \hat X
    \in
    \arg\max_{i\in\mathcal X}
    \widetilde{\rho}_{{\rm x},i}.
\end{equation}
Hence, no quantization is applied when evaluating the stage objective at a stored representative.

\begin{theorem}\label{thm:weakly_comm}
Suppose that $0<p_{\rm a}<1$ and $0<p_{\rm s}<1$, and that the controlled source transition model is communicating, i.e., for every $i,j\in\mathcal X$, there exists a finite sequence of operating modes $o_1,\ldots,o_K$ such that
\begin{equation}
    \left[
    P^{o_1}P^{o_2}\cdots P^{o_K}
    \right]_{ij}>0.
\end{equation}
Then the subset of $\widetilde{\mathcal B}_{\epsilon}$ that is reachable from the post-update reset set $\mathcal B_{\rm r}$ forms a communicating component of the finite belief-MDP.
\end{theorem}

\begin{proof}
Consider a stationary randomized policy that assigns positive probability to every action in $\mathcal A$. Since $0<p_{\rm a}<1$ and $0<p_{\rm s}<1$, every admissible command and status-update outcome has positive probability whenever the corresponding action is selected.

From any finite belief-state, selecting an active action $a=(1,o)$ and successfully delivering both the action packet and the requested status update produces an exact post-update reset belief
\begin{equation}
    \rho^{x,o}_{j,v}
    =
    \mathbf{1}_{\{v=o\}}p^o_{xj}.
\end{equation}
These reset beliefs are included exactly in $\widetilde{\mathcal B}_{\epsilon}$. Hence, whenever source state $x$ has positive probability under the current belief, the corresponding reset belief $\boldsymbol{\rho}^{x,o}$ can be reached with positive probability.

By the communicating property of the controlled source, for any pair of source states $i,j\in\mathcal X$, there exists a finite sequence of operating modes under which the source moves from $i$ to $j$ with positive probability. Since every active action is selected with positive probability and successful command and status-update deliveries also occur with positive probability, the corresponding sequence of post-update reset beliefs occurs with positive probability. Therefore, the reset beliefs communicate with one another.

Every finite belief-state in the reset-reachable subset is introduced through a finite sequence of admissible actions, positive-probability observations, and nearest-representative mappings starting from $\mathcal B_{\rm r}$. Hence, it is reachable from the reset set in the finite model. Conversely, from any such state, an active action followed by successful command and status-update delivery reaches a reset belief with positive probability. Consequently, every pair of states in the reset-reachable subset communicates through $\mathcal B_{\rm r}$, which proves the result.
\end{proof}

\subsection{Lagrangian Relaxation and RVIA}
To solve the finite-state C-belief-MDP, we apply Lagrangian relaxation. Let \(\lambda\geq 0\) denote the Lagrange multiplier. For a given \(\lambda\), the constrained problem is transformed into an unconstrained average-cost belief-MDP with the stage cost
\[
\Gamma(b,a,\lambda)
=
C(b,a)+\lambda\big(G(b,a)-\tau^{\max}\big),
\]
where \(C(b,a)\) is the stage objective cost, including the expected distortion and the expected mode-mismatch penalty, and \(G(b,a)\) is the stage status-update transmission cost. Since \(-\lambda\tau^{\max}\) is independent of the action and belief-state, it does not affect the minimizing action in the Bellman equation.

By Theorem~\ref{thm:weakly_comm}, the finite belief-MDP is communicating and hence weakly communicating. Therefore, following the standard average-cost MDP results for weakly communicating models~\cite[Sec.~8.3]{puterman1994}, the average-cost optimality equation admits a solution, and the optimal average cost is independent of the initial belief-state. 
The corresponding Bellman optimality equation is
\[
\bar \Gamma^*(\lambda)+h(b)
=
\min_{a\in\mathcal{A}}
\left[
\Gamma(b,a,\lambda)
+
\sum_{b'\in\tilde{\mathcal{B}}}
\tilde P(b'|b,a)h(b')
\right],
\]
where \(h(b)\) is the relative value function,
\(\bar \Gamma^*(\lambda)\) is the optimal average cost for a given
\(\lambda\), and \(\tilde P(b'|b,a)\) is the transition probability
of the finite belief-MDP.

Since a closed-form solution is generally intractable, we use RVIA.
At iteration \(n\), the value function is updated as
\[
v_n(b)=
\min_{a\in\mathcal{A}}
\left[
\Gamma(b,a,\lambda)
+
\sum_{b'\in\tilde{\mathcal{B}}}
\tilde P(b'|b,a)h_{n-1}(b')
\right].
\]
Then, the relative value function is normalized with respect to a
reference belief-state \(b_{\rm ref}\) as
\[
h_n(b)=v_n(b)-v_n(b_{\rm ref}).
\]
After convergence, the \(\lambda\)-optimal policy is obtained as
\[
\pi_\lambda^*(b)
\in
\arg\min_{a\in\mathcal{A}}
\left[
\Gamma(b,a,\lambda)
+
\sum_{b'\in\tilde{\mathcal{B}}}
\tilde P(b'|b,a)h(b')
\right].
\]

\subsection{Bisection and Stationary Randomized Policy}

To obtain the optimal policy of the C-belief-MDP, we need to find
the Lagrange multiplier and its corresponding \(\lambda\)-optimal
policy. For a given \(\lambda\), the \(\lambda\)-optimal policy
\(\pi^*_{\lambda}\) is obtained by solving the unconstrained
Lagrangian relaxed belief-MDP using RVIA, as described in the
previous subsection.

The Lagrange multiplier is found using bisection. Let
\(\lambda_1\) denote a multiplier whose corresponding policy
satisfies the communication constraint, and let \(\lambda_2\)
denote a multiplier whose corresponding policy violates the
constraint. At each bisection step, we set
\[
\bar{\lambda}=\frac{\lambda_1+\lambda_2}{2}.
\]
Then, the policy \(\pi^*_{\bar{\lambda}}\) corresponding to
\(\bar{\lambda}\) is computed using RVIA. If the resulting policy
satisfies the constraint, i.e.,
\[
\bar G^{\pi^*_{\bar{\lambda}}}\leq \tau^{\max},
\]
we set \(\lambda_1=\bar{\lambda}\). Otherwise, we set
\(\lambda_2=\bar{\lambda}\). This procedure continues until
\[
|\lambda_1-\lambda_2|\leq \zeta,
\]
where \(\zeta\) is a sufficiently small constant.

If the policy corresponding to the optimal Lagrange multiplier
satisfies the constraint with equality, it is optimal for the
C-belief-MDP. However, since the action space is discrete, there is
generally no guarantee that a deterministic \(\lambda\)-optimal
policy satisfies the constraint with equality. Therefore, we construct a randomized policy by randomizing
between two deterministic $\lambda$-optimal policies:
one satisfying the constraint and one violating it. These policies correspond to the
multipliers \(\lambda_1\) and \(\lambda_2\) obtained by the
bisection procedure. This randomized structure follows from standard
CMDP results for finite-state problems~\cite{beutler}.

Let \(\eta\in[0,1]\) denote the randomization factor. The stationary
randomized policy is given by
\[
\pi^*(b)=
\begin{cases}
\pi^*_{\lambda_1}(b), & \text{with probability } \eta,\\
\pi^*_{\lambda_2}(b), & \text{with probability } 1-\eta,
\end{cases}
\]
for each belief-state \(b\in\tilde{\mathcal{B}}\). The
randomization factor \(\eta\) is selected such that the average
communication constraint is satisfied with equality, i.e.,
\[
\bar G^{\pi^*}=\tau^{\max}.
\]
Since deriving \(\eta\) in closed form is generally non-trivial, we
compute it numerically~\cite[Sec.~3.2]{randomizationfactor}. The
resulting policy \(\pi^*\) is the stationary randomized policy used
to solve the finite-state C-belief-MDP.

\section{Low-Complexity Transmission Policy} 
In this section, we develop a low-complexity policy using the
Lyapunov drift-plus-penalty method. The SRP derived in the previous
section requires solving a finite-state C-belief-MDP, whose complexity
increases rapidly with the number of source states and operating
modes. To reduce this complexity, we develop an online policy that
avoids solving the full C-belief-MDP and instead makes decisions
slot by slot based on the current system information.

According to the Lyapunov drift-plus-penalty approach, the
time-average communication constraint is transformed into a virtual
queue. Let \(q(t)\) denote the virtual queue associated with the
constraint in \eqref{pmain} at slot \(t\). The virtual queue evolves as
\[
q(t+1)=\max\big\{q(t)+r(t)p_{\rm a}-\tau^{\max},0\big\}.
\]
Since the destination cannot always observe the command-channel
outcome, we use the expected transmission cost
$\mathbb{E}\{\tau(t)\mid a(t)\}=r(t)p_{\rm a}$. Stabilizing this virtual queue ensures that the
time-average status-update transmission constraint is satisfied.

Following the standard Lyapunov drift-plus-penalty procedure, we
use the quadratic Lyapunov function
\[
L(q(t))=\frac{1}{2}q^2(t).
\]
Let \(z(t)=\{b(t),q(t)\}\) denote the state used by the DPP policy
at slot \(t\), where \(b(t)\) is the belief-state and \(q(t)\) is the
virtual queue. The conditional Lyapunov drift is defined as
\[
\Delta(z(t))
=
\mathbb{E}\big\{
L(q(t+1))-L(q(t))
\mid z(t)
\big\}.
\]
Since the action taken at slot \(t\) affects the next belief-state
and the next estimate, we consider the drift plus the one-step
expected objective penalty, given by
\[
\Delta(z(t))
+
V\bar C(b(t),a(t)),
\]
where \(V>0\) controls the tradeoff between minimizing the objective
and satisfying the status-update transmission constraint. The one-step expected objective cost is
\[
\bar C(b(t),a(t))
=
\bar D(b(t),a(t))+\beta\bar M(b(t),a(t)),
\]
where \(\bar D(b(t),a(t))\) and \(\bar M(b(t),a(t))\) are the expected next-slot distortion and mode-mismatch penalty, respectively.
In the following, we derive an upper bound on this expression and
obtain a per-slot decision rule by minimizing the resulting bound.

To derive the upper bound, we use the inequality
\[
\big(\max\{A_1-A_2+A_3,0\}\big)^2
\leq
A_1^2+A_2^2+A_3^2+2A_1(A_3-A_2),
\]
for \(A_1,A_2,A_3\geq 0\). Then, from the virtual queue update, we have
\begin{align}
q^2(t+1)
&\leq q^2(t)+(\tau^{\max})^2+r^2(t)p_{\rm a}^2
\nonumber\\
&\quad+2q(t)\big(r(t)p_{\rm a}-\tau^{\max}\big).
\end{align}
Since $r(t)p_{\rm a}\in[0,1]$, we have
$r^2(t)p_{\rm a}^2\leq r(t)p_{\rm a}$.
Hence, for a given action $a(t)$, the conditional
drift is upper bounded as
\begin{align}\label{upperZ_action}
\Delta(z(t))
&\leq
\frac{1}{2}\big(\tau^{\max}\big)^2
+
\frac{1}{2}r(t)p_a \nonumber\\
&\quad+
q(t)
\Big(
r(t)p_a
-
\tau^{\max}
\Big).
\end{align}

The one-step expected objective cost is computed from the possible
belief-states after taking action \(a(t)\). Let $Y_a(t)$ denote a possible observation under action $a(t)$, and let
$\rho^{a,Y_a}_{x,i}(t+1)$, $\rho^{a,Y_a}_{u,v}(t+1)$, and
$\hat{X}^{a,Y_a}(t+1)$ denote, respectively, the resulting source-state
belief, operating-mode belief, and source-state estimate. Then,
\begin{align}\label{expD}
\bar D(b(t),a(t))
&=
\sum_{Y_a(t)}
\Pr\big(Y_a(t)\mid b(t),a(t)\big) \nonumber\\
&\quad\times
\sum_{i\in\mathcal{X}}
\rho_{\mathrm{x},i}^{a,Y_a}(t+1)
D\big(i,\hat X^{a,Y_a}(t+1)\big).
\end{align}
The corresponding expected mode-mismatch penalty is
\begin{align}
\bar{M}(b(t),a(t))
&=
\sum_{Y_a(t)}
\Pr\!\left(Y_a(t)\mid b(t),a(t)\right)
\nonumber\\
&\quad\times
\sum_{v\in\mathcal{U}}
\rho^{a,Y_a}_{u,v}(t+1)
\mathbf{1}_{\left\{
v\neq
\phi\!\left(\hat{X}^{a,Y_a}(t+1)\right)
\right\}} .
\tag{75}
\end{align}
These expressions capture the effect of the action on the next
belief-state through the command-channel outcome, the status-update
outcome, and the received observation.

By adding the weighted expected objective penalty to the drift upper
bound \eqref{upperZ_action}, we obtain
\begin{align}
&\Delta(z(t))
+
V\bar C(b(t),a(t))
\nonumber\\
&\leq
\frac{1}{2}\big(\tau^{\max}\big)^2
+
\frac{1}{2}r(t)p_a
+
q(t)
\Big(
r(t)p_a
-
\tau^{\max}
\Big)
\nonumber\\
&+
V\bar C(b(t),a(t)).
\end{align}
Moreover, the terms \(\frac{1}{2}(\tau^{\max})^2\) and
\(-q(t)\tau^{\max}\) are independent of the action. Therefore, at each
slot \(t\), the DPP policy selects the action
\begin{align}
a^{\mathrm{DPP}}(t)
\in
\arg\min_{a(t)\in\mathcal{A}}
\Big[
V&\bar C(b(t),a(t))
\notag\\&+
\left(q(t)+\frac{1}{2}\right)r(t)p_a
\Big].
\end{align}

\section{Learning-Based Policy}

In this section, we develop a learning-based policy using deep Q-learning. Similar to the SRP, we handle the average communication constraint through Lagrangian relaxation. However, instead of solving the Lagrangian relaxed belief-MDP by RVIA, we use a deep Q-network (DQN) to approximate the \(\lambda\)-optimal policy for a given Lagrange multiplier \(\lambda\).

For a given \(\lambda\), the immediate reward is defined as the negative of the belief-MDP Lagrangian cost, i.e.,
\[
R_\lambda(b(t),a(t))
=
-\Gamma(b(t),a(t),\lambda),
\]
where
\[
\Gamma(b(t),a(t),\lambda)
=
C(b(t),a(t))
+
\lambda\big(G(b(t),a(t))-\tau^{\max}\big).
\]
The state and action spaces of the DDQN are the same as those of the belief-MDP. Specifically, the input state is the belief-state $b(t)$, which determines
the estimate $\hat{X}(t)$ and hence the desired operating mode
$u^\star(t)=\phi(\hat{X}(t))$, while the output layer contains one value
for each action $a(t)\in\mathcal{A}$.

The training is performed using Double DQN (DDQN),
including experience replay, a target network, and an
$\epsilon$-greedy exploration strategy. The implementation details and hyperparameters are provided in the numerical results section.

Finally, the Lagrange multiplier is selected using the same bisection procedure as in the SRP. In each bisection step, DDQN is used to obtain the corresponding \(\lambda\)-optimal policy. The final learning-based policy is obtained by randomizing between the two DDQN-based policies associated with the two final multipliers, in the same manner as the SRP.

\section{Numerical Results}\label{NRS}
In this section, we evaluate the proposed stationary randomized policy obtained using relative value iteration (RVIA), the drift-plus-penalty (DPP) policy, and the learning-based Double deep Q-network (DDQN) policy. For comparison, we also consider a randomized-request (RR) baseline policy, whose definition is provided below. The RVIA policy serves as the model-aware performance reference and is obtained by solving the finite C-belief-MDP constructed using the $\epsilon$-reachable approximation introduced in Section~III-C. In contrast, the DPP and DDQN policies operate directly on the continuous joint-belief state and do not require a finite approximation of the belief space. The DPP policy makes online decisions based on the current joint belief and the virtual communication queue, whereas DDQN learns the long-term value of the available actions from interactions with the system.

\textit{Baseline policy:} To assess the benefit of goal-oriented and belief-dependent status updating, we consider a randomized-request (RR) baseline. At every slot, RR sends an operating command determined by the current source-state estimate,
\begin{equation}
    o(t)=\phi(\hat X(t)).
\end{equation}
Independently of the current joint belief, it requests a status update with probability
\begin{equation}
    \xi
    =
    \min
    \left\{
        \frac{\tau^{\max}}{p_a},1
    \right\}.
\end{equation}
Hence, if no status update is requested, RR applies the command-only action $a(t)=(0,o(t))$, whereas if an update is requested, it applies $a(t)=(1,o(t))$. Since an actual status-update transmission occurs only when the request packet is successfully delivered over the command channel, the resulting average communication cost satisfies
\begin{equation}
    \mathbb E[\tau(t)]
    =
    p_a\xi
    =
    \min\{\tau^{\max},p_a\}.
\end{equation}
Thus, RR continuously updates the commanded operating mode according to the current estimate while using the available status-update communication budget without adapting the request instants to the current joint belief. Its comparison with RVIA, DPP, and DDQN therefore quantifies the gain obtained from belief-dependent, goal-oriented update timing.

For numerical evaluation, we adopt a simple time-invariant rule for the desired operating mode by partitioning the source-state space into $U$ consecutive regions, i.e.,
\begin{equation}
    \phi(\hat X)
    =
    \left\lfloor
    \frac{(\hat X-1)U}{N}
    \right\rfloor+1.
\end{equation}
Accordingly, smaller estimated source states are associated with lower-index operating modes, whereas larger estimated source states are associated with higher-index modes. This particular rule is used only for numerical illustration; the proposed framework is not
restricted to this mapping.

Unless otherwise stated, we consider $N=4$ source states and $U=2$ operating modes, with controlled transition matrices
\begin{equation}
\mathbf P^1=
\begin{bmatrix}
0.70 & 0.25 & 0.05 & 0    \\
0.10 & 0.65 & 0.20 & 0.05 \\
0.05 & 0.15 & 0.60 & 0.20 \\
0.02 & 0.08 & 0.20 & 0.70
\end{bmatrix},
\end{equation}
and
\begin{equation}
\mathbf P^2=
\begin{bmatrix}
0.85 & 0.15 & 0    & 0    \\
0.30 & 0.60 & 0.10 & 0    \\
0.05 & 0.35 & 0.50 & 0.10 \\
0.02 & 0.18 & 0.40 & 0.40
\end{bmatrix}.
\end{equation}
The nominal command- and status-update success probabilities are
$p_a=0.85$ and $p_s=0.20$, respectively. We set
$\tau^{\max}=0.30$ and $\beta=0.5$, and use the absolute tracking
distortion
\begin{equation}
    D(X(t),\hat X(t))=|X(t)-\hat X(t)|.
\end{equation}
The initial joint belief is selected from the post-update reset set corresponding to source state $1$ and operating mode $2$, i.e.,
\begin{equation}
\rho_{1,2}(1)=0.85,\qquad
\rho_{2,2}(1)=0.15,
\end{equation}
with all remaining components equal to zero.

For the RVIA implementation, the finite joint-belief space is constructed using the $\epsilon$-reachable approximation described in Section~\ref{III-C}, which recursively expands the reachable beliefs until the finite set is closed under all positive-probability belief transitions up to the prescribed tolerance.

For DPP, we use $V=100$. For the learning-based policy, we employ a Double deep Q-network (DDQN) that operates directly on the continuous joint-belief state, without belief discretization. The network consists of two fully connected hidden layers with $128$ ReLU units each. Training uses experience replay, a target network, the Adam optimizer, and an $\epsilon$-greedy exploration strategy. The replay-buffer size is $10^5$, the mini-batch size is $128$, and the learning rate is $10^{-4}$. The discount factor is set to $0.99$, and the target network is updated every $1000$ gradient steps.

For each fixed Lagrange multiplier $\lambda$, a separate DDQN is trained using the Lagrangian reward. The corresponding greedy policy is then evaluated to estimate its average communication cost. Bisection over $\lambda$ is continued until the multiplier interval is below $10^{-3}$. The final learning-based policy is obtained by randomizing between the learned feasible and violating endpoint policies, with the randomization factor determined numerically to
satisfy the communication constraint.


\subsection{Accuracy of the $\epsilon$-Reachable Belief Approximation}

To evaluate the finite belief-state approximation under a challenging operating condition, we consider a low command-channel success probability of $p_a=0.1$. In this regime, successful command delivery and the associated post-update belief resets occur less frequently, allowing the belief process to evolve for longer periods without reset and making its finite-state representation more demanding. This value of $p_a$ is used only in this subsection; the remaining numerical results use the nominal value $p_a=0.85$.

As a projection-free reference, we consider the always-idle policy. Under this policy, the operating mode remains fixed at its initial value and the source evolves according to the corresponding transition matrix. The source-state belief therefore converges to the stationary distribution of this Markov chain. For the considered parameters, this distribution is $[0.164561,\,0.298672,\,0.292193,\,0.244574]$, for which the MAP estimate is state $2$. The desired and actual operating modes consequently coincide, yielding zero mode-mismatch cost, while the steady-state average distortion is $0.945902$. Hence, the long-term objective of the always-idle policy in the original continuous-belief model is $0.945902$, which provides a useful sanity reference for the numerical solution.

To quantify the finite-state approximation, we measure the Euclidean distance between each exact one-step successor belief and its finite-state representative. Specifically, for an exact successor $\boldsymbol{\rho}'$ and its represented belief $\widetilde{\boldsymbol{\rho}}'$, we define
\begin{equation}
e_{L_2}
=
\left\|
\boldsymbol{\rho}'
-
\widetilde{\boldsymbol{\rho}}'
\right\|_2.
\end{equation}
By construction of the $\epsilon$-reachable belief set, every positive-probability successor of a stored belief satisfies $e_{L_2}\leq\epsilon$. We additionally report the average successor-representation error to characterize the typical approximation accuracy.

For $\epsilon=10^{-2}$, the construction results in $3383$ finite belief states. The mean Euclidean successor-representation error is $5.255\times10^{-3}$, while the maximum error is $9.995\times10^{-3}$, consistent with the prescribed approximation tolerance. The corresponding mean and maximum $L_1$ errors are $1.198\times10^{-2}$ and $2.643\times10^{-2}$, respectively. These results confirm that the finite model is recursively closed under the belief dynamics up to the prescribed Euclidean tolerance. The policy obtained from this finite model is subsequently evaluated using the original continuous-belief dynamics, so the reported performance metrics do not involve belief projection during evaluation.

\begin{table}[!t]
\centering
\caption{Accuracy of the $\epsilon$-reachable belief approximation.}
\label{tab:rvia_epsilon}
\setlength{\tabcolsep}{5pt}
\begin{tabular}{c|c|c|c}
\hline
$\epsilon$ &
$|\widetilde{\mathcal B}_{\epsilon}|$ &
\shortstack{Mean successor\\error ($L_2$)} &
\shortstack{Maximum successor\\error ($L_2$)} \\
\hline
$10^{-2}$ & $3383$ & $5.255\times10^{-3}$ & $9.995\times10^{-3}$ \\
\hline
\end{tabular}
\end{table}
\subsection{Policy Structure and Action Selection}
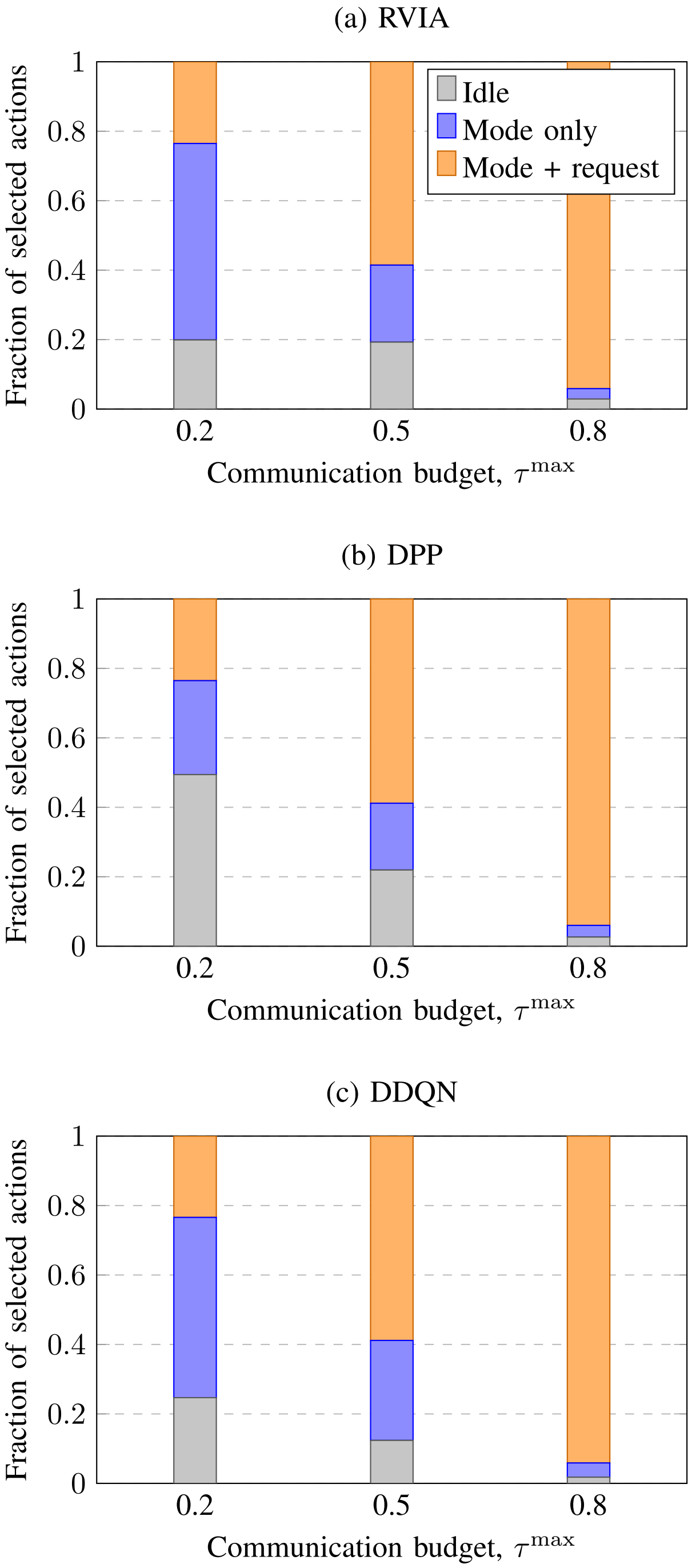
\begin{figure}[!t]
\centering

\begin{minipage}{0.95\linewidth}
\centering
\begin{tikzpicture}
\begin{axis}[
    ybar stacked,
    width=\linewidth,
    height=5.6cm,
    bar width=14pt,
    ymin=0,
    ymax=1,
    xlabel={Communication budget, $\tau^{\max}$},
    ylabel={Fraction of selected actions},
    symbolic x coords={0.2,0.5,0.8},
    xtick=data,
    enlarge x limits=0.25,
    grid=both,
    grid style=dashed,
    title={(a) RVIA},
    legend style={at={(0.98,0.98)},anchor=north east},
    legend cell align=left,
]
\addplot+[fill=gray!45,draw=gray!70!black]
coordinates {
    (0.2,0.19906)
    (0.5,0.19276)
    (0.8,0.028926)
};
\addlegendentry{Idle}

\addplot+[fill=blue!45,draw=blue]
coordinates {
    (0.2,0.56565)
    (0.5,0.22177)
    (0.8,0.029897)
};
\addlegendentry{Mode only}

\addplot+[fill=orange!60,draw=orange!80!black]
coordinates {
    (0.2,0.23529)
    (0.5,0.58548)
    (0.8,0.94118)
};
\addlegendentry{Mode + request}
\end{axis}
\end{tikzpicture}
\end{minipage}

\vspace{0.4cm}

\begin{minipage}{0.95\linewidth}
\centering
\begin{tikzpicture}
\begin{axis}[
    ybar stacked,
    width=\linewidth,
    height=5.6cm,
    bar width=14pt,
    ymin=0,
    ymax=1,
    xlabel={Communication budget, $\tau^{\max}$},
    ylabel={Fraction of selected actions},
    symbolic x coords={0.2,0.5,0.8},
    xtick=data,
    enlarge x limits=0.25,
    grid=both,
    grid style=dashed,
    title={(b) DPP},
]
\addplot+[fill=gray!45,draw=gray!70!black]
coordinates {
    (0.2,0.49422)
    (0.5,0.21952)
    (0.8,0.026437)
};

\addplot+[fill=blue!45,draw=blue]
coordinates {
    (0.2,0.27049)
    (0.5,0.19225)
    (0.8,0.033473)
};

\addplot+[fill=orange!60,draw=orange!80!black]
coordinates {
    (0.2,0.23530)
    (0.5,0.58824)
    (0.8,0.94009)
};
\end{axis}
\end{tikzpicture}
\end{minipage}

\vspace{0.4cm}

\begin{minipage}{0.95\linewidth}
\centering
\begin{tikzpicture}
\begin{axis}[
    ybar stacked,
    width=\linewidth,
    height=5.6cm,
    bar width=14pt,
    ymin=0,
    ymax=1,
    xlabel={Communication budget, $\tau^{\max}$},
    ylabel={Fraction of selected actions},
    symbolic x coords={0.2,0.5,0.8},
    xtick=data,
    enlarge x limits=0.25,
    grid=both,
    grid style=dashed,
    title={(c) DDQN},
]
\addplot+[fill=gray!45,draw=gray!70!black]
coordinates {
    (0.2,0.24680)
    (0.5,0.12384)
    (0.8,0.017864)
};

\addplot+[fill=blue!45,draw=blue]
coordinates {
    (0.2,0.51910)
    (0.5,0.28771)
    (0.8,0.041012)
};

\addplot+[fill=orange!60,draw=orange!80!black]
coordinates {
    (0.2,0.23410)
    (0.5,0.58845)
    (0.8,0.94112)
};
\end{axis}
\end{tikzpicture}
\end{minipage}

\caption{Action-selection structure of RVIA, DPP, and DDQN for different communication budgets, where $N=4$, $U=2$, $p_a=0.85$, $p_s=0.20$, and $\beta=0.5$.}
\label{fig:action_mix}
\end{figure}

Fig.~\ref{fig:action_mix} provides further insight into the structure of the proposed policies by separating the selected actions into idle, mode-only, and mode-plus-request actions. A common behavior across all three policies is that the fraction of mode-plus-request actions increases almost linearly with the communication budget. This follows directly from the resource model: since a requested status update incurs an expected communication cost of $p_a$, a policy that uses the available budget satisfies approximately $\Pr\{r=1\}=\tau^{\max}/p_a$. For $p_a=0.85$, the resulting request fractions are $0.235$, $0.588$, and $0.941$ for $\tau^{\max}=0.2$, $0.5$, and $0.8$, respectively, which closely match the behavior of all three policies. Hence, their main structural difference lies in how the remaining non-request slots are used. Under a limited communication budget, RVIA and DDQN employ mode-only actions considerably more frequently than DPP. Since mode-only commands do not consume the status-update communication budget, they allow the controller to adjust the source operating mode even when requesting additional status information is too costly. DPP, in contrast, remains idle more frequently in this regime, reflecting its one-step drift-plus-penalty decision rule. As the communication budget increases, a larger fraction of slots is allocated to status-update requests and the opportunity for either idle or mode-only actions decreases. At $\tau^{\max}=0.8$, almost all slots contain a status-update request and the action structures of the three policies therefore become very similar. These results show that the benefit of joint control and status updating is particularly important under limited communication resources, where the policies must decide not only when to request new information but also whether to use the remaining slots for operating-mode control or remain idle.

\subsection{Performance Comparison}
\begin{figure}[!t]
\centering
\begin{tikzpicture}
\begin{axis}[
    width=0.95\linewidth,
    xlabel={Communication budget, $\tau^{\max}$},
    ylabel={Average objective, $\bar D+\beta\bar M$},
    xmin=0.0, xmax=1,
    ymin=0.82, ymax=0.95,
    grid=both, grid style=dashed,
    unbounded coords=discard,
    legend style={at={(0.97,0.97)},anchor=north east},
    legend cell align=left,
]
\addplot+[forget plot,color=blue,mark=square,
mark options={solid},line width=1.3pt,mark size=3pt]
    coordinates {
        (0.0,0.9061771733) (0.20,0.8836111398)
        (0.40,0.8609033140) (0.60,0.8390391089) (0.80,0.8238269828) (1,0.8220941914)
    };

\addplot+[forget plot,color=red,dashed,mark=o,
mark options={solid},line width=1.3pt,mark size=3pt]
    coordinates {
        (0.0,0.9459021704) (0.20,0.9088824627) 
        (0.40,0.8753728425) (0.60,0.8462317380) (0.80,0.8289594426) (1,0.8283244300)
    };

\addplot+[forget plot,color=black,dotted,mark=*,
line width=1.3pt,mark size=3pt]
    coordinates {
        (0.0,0.9315222623) (0.20,0.8991) (0.30,nan)
        (0.40,0.8713759382) (0.60,0.8438299472) (0.80,0.8273583398) (1,0.8255184264)
    };

\addplot+[forget plot,color=orange,dashdotted,mark=triangle,
mark options={solid},line width=1.3pt,mark size=3pt]
    coordinates {
        (0.0,0.9458417778) (0.20,0.9099064444)(0.40,0.8786731111) (0.60,0.8520702222) (0.80,0.8297731111)(1,0.8293564444)
    };

\addlegendimage{color=blue,mark=square,
mark options={solid},line width=1.3pt}
\addlegendentry{RVIA}

\addlegendimage{color=red,dashed,mark=o,
mark options={solid},line width=1.3pt}
\addlegendentry{DPP}

\addlegendimage{color=black,dotted,mark=*,
line width=1.3pt}
\addlegendentry{DDQN}

\addlegendimage{color=orange,dashdotted,mark=triangle,
mark options={solid},line width=1.3pt}
\addlegendentry{RR}

\end{axis}
\end{tikzpicture}
\caption{Average objective versus the communication budget for
different policies, where $N=4$, $U=2$, $p_a=0.85$, $p_s=0.20$,
$\beta=0.5$, and $V=100$ for DPP.}
\label{fig:objective_vs_tau}
\end{figure}
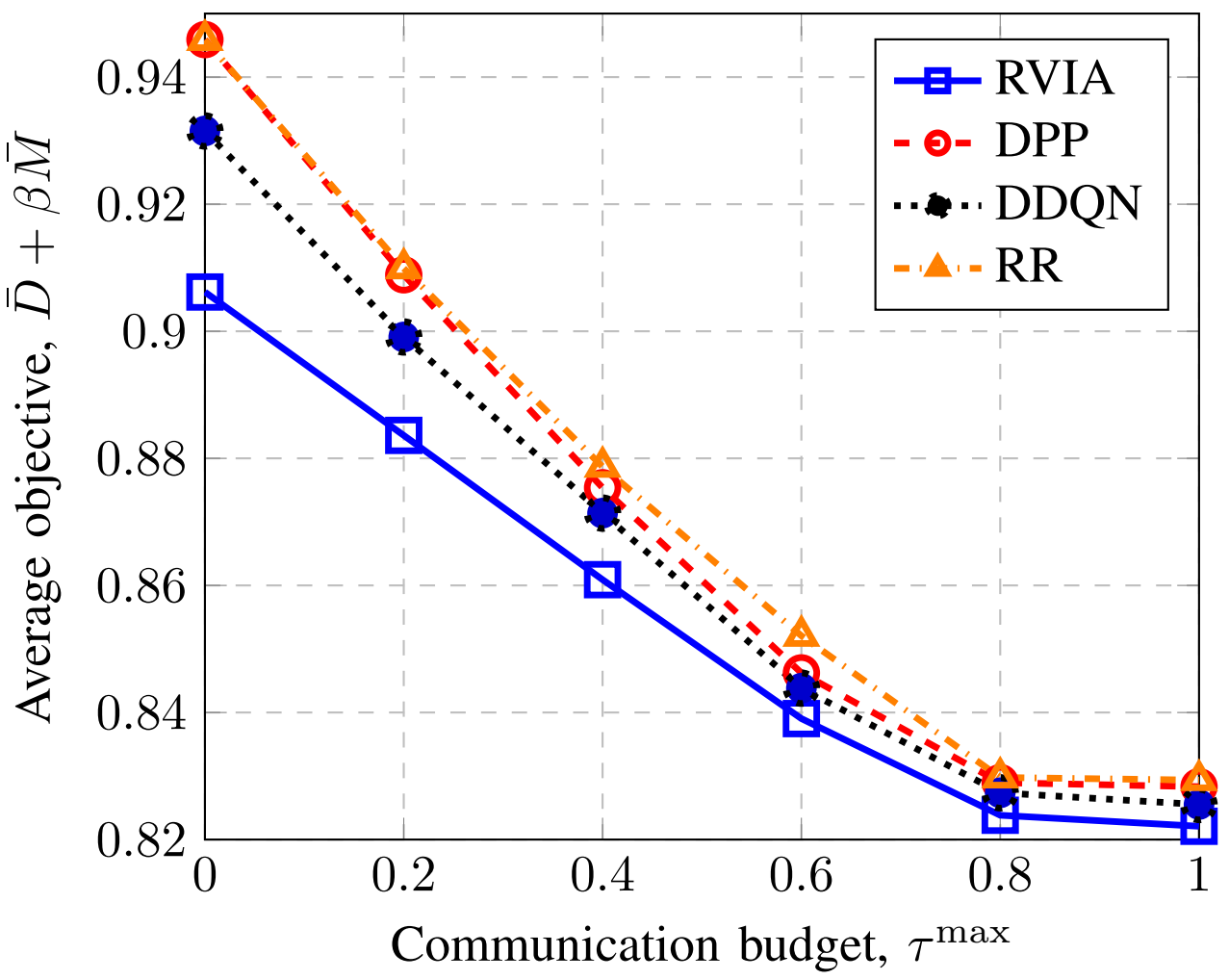

Fig.~\ref{fig:objective_vs_tau} shows the average objective as a function of the communication budget $\tau^{\max}$. As expected, the objective decreases for all policies as the communication budget increases, since more frequent status updates allow the sink to track the source more accurately and make better operating-mode decisions. RVIA achieves the lowest objective over the entire range of $\tau^{\max}$, followed closely by DDQN, while DPP and RR exhibit higher costs. The performance gap is more pronounced when the communication budget is limited. In particular, even at $\tau^{\max}=0$, RVIA achieves a lower objective than the other policies by exploiting command-only actions, which incur no status-update communication cost and can still adjust the source operating mode based on the available belief. As $\tau^{\max}$ increases, the performance differences gradually decrease, and all policies approach a saturation region. This is particularly evident for $\tau^{\max}\geq0.8$, where further increasing the budget provides only a small improvement, since the available communication budget is already close to the maximum average transmission rate determined by $p_a=0.85$. Overall, the results show that belief-dependent joint control and status-update scheduling is most beneficial when communication resources are scarce, whereas the advantage becomes smaller when frequent status updating is possible.

\begin{figure}[!t]
\centering
\begin{tikzpicture}
\begin{axis}[
    width=0.95\linewidth,
    xlabel={Status-update success probability, $p_s$},
    ylabel={Average objective, $\bar D+\beta\bar M$},
    xmin=0.1, xmax=0.9,
    xtick={0.1,0.3,0.5,0.7,0.9},
    grid=both, grid style=dashed,
    unbounded coords=discard,
    legend style={at={(0.97,0.97)},anchor=north east},
    legend cell align=left,
]
\addplot+[forget plot,color=blue,mark=square,
mark options={solid},line width=1.3pt,mark size=3pt]
    coordinates {
        (0.1, 0.9047157321)(0.3,0.8579751258)(0.5,0.8134233219)(0.7,0.7729113013)(0.9,0.7361359863)
    };

\addplot+[forget plot,color=red,dashed,mark=o,
mark options={solid},line width=1.3pt,mark size=3pt]
    coordinates {
        (0.1,0.9177022305)(0.3,0.8664429672)(0.5,0.8218175772)(0.7,0.7834912149)(0.9,0.7511372856)
    };

\addplot+[forget plot,color=black,dotted,mark=*,
line width=1.3pt,mark size=3pt]
    coordinates {
        (0.1,0.9121608396) (0.3,0.8611254698) (0.5,0.8178754356)
        (0.7,0.7761268196) (0.9,0.74010453219)
    };

\addplot+[forget plot,color=orange,dashdotted,mark=triangle,
mark options={solid},line width=1.3pt,mark size=3pt]
    coordinates {
        (0.1,0.9180948783) (0.3,0.8723529262) (0.5,0.8362475304)
        (0.7,0.8047195083) (0.9,0.7764585666)
    };

\addlegendimage{color=blue,mark=square,
mark options={solid},line width=1.3pt}
\addlegendentry{RVIA}

\addlegendimage{color=red,dashed,mark=o,
mark options={solid},line width=1.3pt}
\addlegendentry{DPP}

\addlegendimage{color=black,dotted,mark=*,
line width=1.3pt}
\addlegendentry{DDQN}

\addlegendimage{color=orange,dashdotted,mark=triangle,
mark options={solid},line width=1.3pt}
\addlegendentry{RR}

\end{axis}
\end{tikzpicture}
\caption{Average objective versus the status-update success
probability for different policies, where $N=4$, $U=2$,
$p_a=0.85$, $\tau^{\max}=0.30$, $\beta=0.5$, and $V=100$ for DPP.}
\label{fig:objective_vs_ps}
\end{figure}
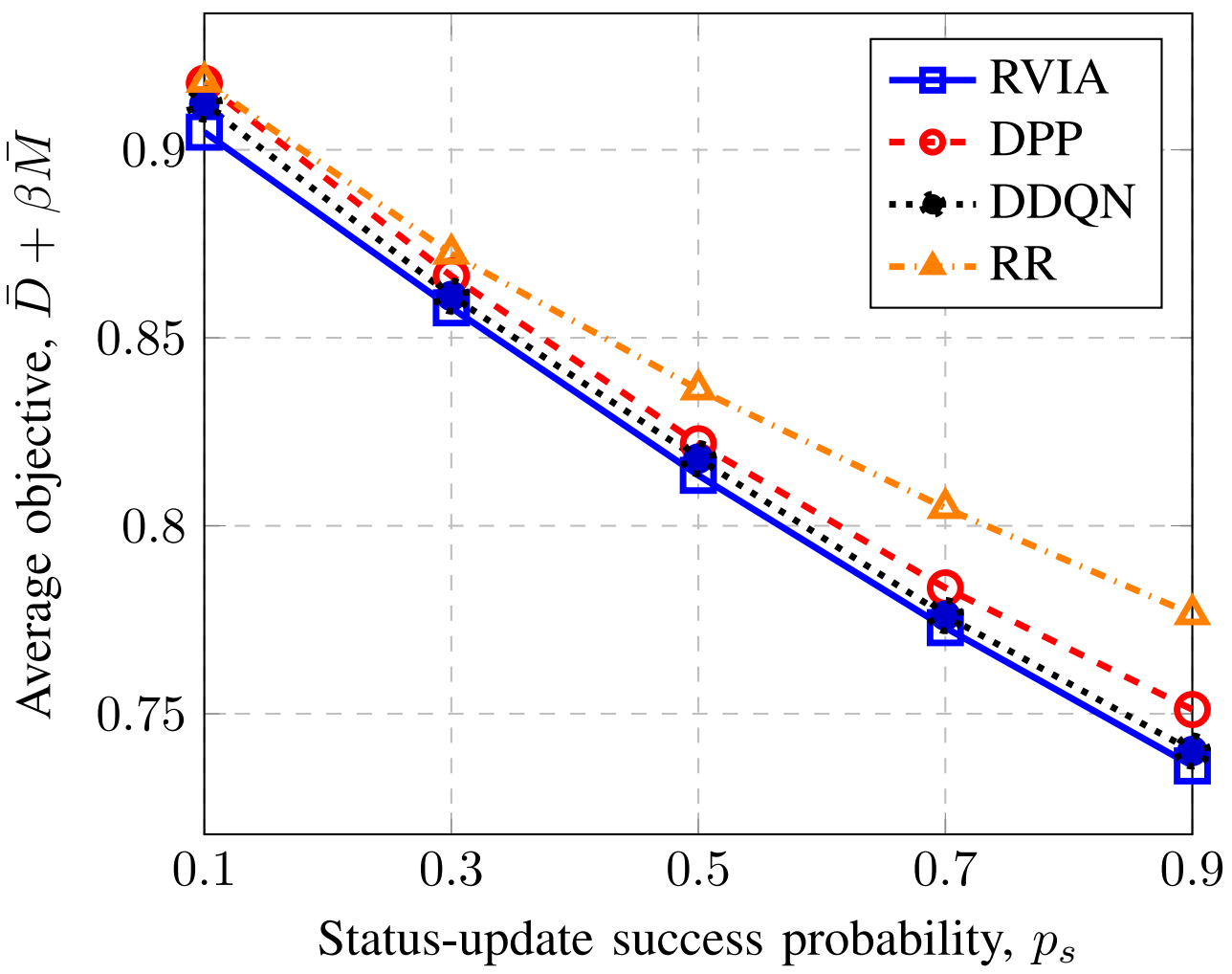

Fig.~\ref{fig:objective_vs_ps} illustrates the average objective as a function of the status-update success probability $p_s$. It can be seen that the average objective decreases for all policies as $p_s$ increases. This is expected, since a higher update-success probability makes each requested transmission more useful, improves the sink's state tracking accuracy, and reduces the likelihood of unsuitable operating-mode decisions.
Among the considered policies, RVIA achieves the best performance over the whole range of $p_s$, while DDQN closely follows it and consistently outperforms DPP and RR. The DPP policy also improves as $p_s$ increases, but remains above RVIA and DDQN. The RR baseline provides the highest objective for all values of $p_s$, since it uses the communication budget without adapting the update decisions to the current joint belief.
It is also observed that the gain of the proposed policies over RR becomes more visible as $p_s$ increases. In particular, when status updates are more likely to be successfully delivered, intelligently selecting when to request updates becomes more beneficial, since the requested transmissions are more likely to translate into useful information at the sink. Overall, the results show that better status-update reliability improves all schemes, while the proposed belief-aware policies are able to exploit this reliability more effectively.

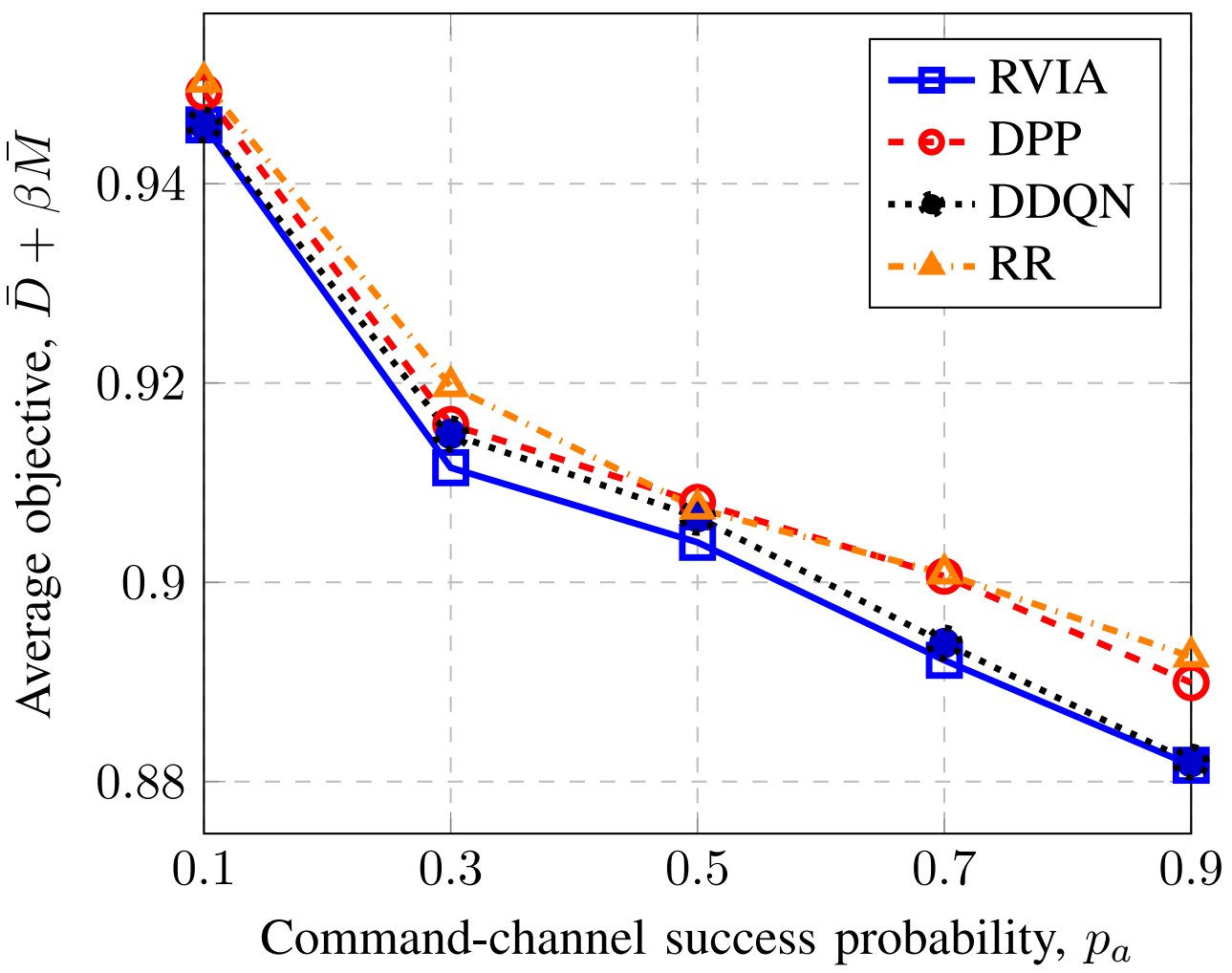
\begin{figure}[!t]
\centering
\begin{tikzpicture}
\begin{axis}[
    width=0.95\linewidth,
    xlabel={Command-channel success probability, $p_a$},
    ylabel={Average objective, $\bar D+\beta\bar M$},
    xmin=0.1, xmax=0.9,
    xtick={0.1,0.3,0.5,0.7,0.9},
    grid=both, grid style=dashed,
    unbounded coords=discard,
    legend style={at={(0.97,0.97)},anchor=north east},
    legend cell align=left,
]
\addplot+[forget plot,color=blue,mark=square,
mark options={solid},line width=1.3pt,mark size=3pt]
    coordinates {
        (0.1,0.9459021704)(0.3,0.9115007967) (0.5,0.9040145042) (0.7,0.8921756171)
        (0.9,0.8816402865)
    };

\addplot+[forget plot,color=red,dashed,mark=o,
mark options={solid},line width=1.3pt,mark size=3pt]
    coordinates {
        (0.1,0.9491719499) (0.3,0.9158381309) (0.5,0.9080201229)
        (0.7,0.9006074309) (0.9,0.8899257887)
    };

\addplot+[forget plot,color=black,dotted,mark=*,
line width=1.3pt,mark size=3pt]
    coordinates {
        (0.1,0.9459021704) (0.3,0.9148914973) (0.5,0.9065283862 )
        (0.7,0.8939015045 ) (0.9,0.8819522407 )
    };

\addplot+[forget plot,color=orange,dashdotted,mark=triangle,
mark options={solid},line width=1.3pt,mark size=3pt]
    coordinates {
        (0.1,0.9502255416) (0.3,0.9196712707) (0.5,0.9073841586)
        (0.7,0.9008714650) (0.9,0.8925389757)
    };

\addlegendimage{color=blue,mark=square,
mark options={solid},line width=1.3pt}
\addlegendentry{RVIA}

\addlegendimage{color=red,dashed,mark=o,
mark options={solid},line width=1.3pt}
\addlegendentry{DPP}

\addlegendimage{color=black,dotted,mark=*,
line width=1.3pt}
\addlegendentry{DDQN}

\addlegendimage{color=orange,dashdotted,mark=triangle,
mark options={solid},line width=1.3pt}
\addlegendentry{RR}

\end{axis}
\end{tikzpicture}
\caption{Average objective versus the command-channel success
probability for different policies, where $N=4$, $U=2$,
$p_s=0.20$, $\tau^{\max}=0.30$, $\beta=0.5$, and $V=100$ for DPP.}
\label{fig:objective_vs_pa}
\end{figure}

Fig.~\ref{fig:objective_vs_pa} illustrates the average
objective as a function of the command-channel success
probability $p_{\rm a}$. It can be observed that the
average objective decreases for all considered policies
as $p_{\rm a}$ increases. This is because a more reliable
command channel increases the likelihood that the selected
operating mode is applied and that a requested status
update is transmitted. In particular, when
$p_{\rm a}<\tau^{\max}$, even requesting an update at
every slot cannot fully utilize the available communication
budget. This partly explains the relatively large
improvement observed as $p_{\rm a}$ increases from
$0.1$ to $0.3$.
For $p_{\rm a}\geq\tau^{\max}$, the average objective
continues to decrease, although the maximum achievable
average transmission rate is limited by the communication
budget. This improvement highlights the benefit of more
reliable operating-mode control. RVIA and DDQN achieve
close performance and generally outperform DPP and RR,
particularly at higher command-channel success
probabilities. These results demonstrate the importance
of command reliability even when the status-update
transmission budget remains unchanged.

\subsection{Effect of the Mode-Mismatch Weight}
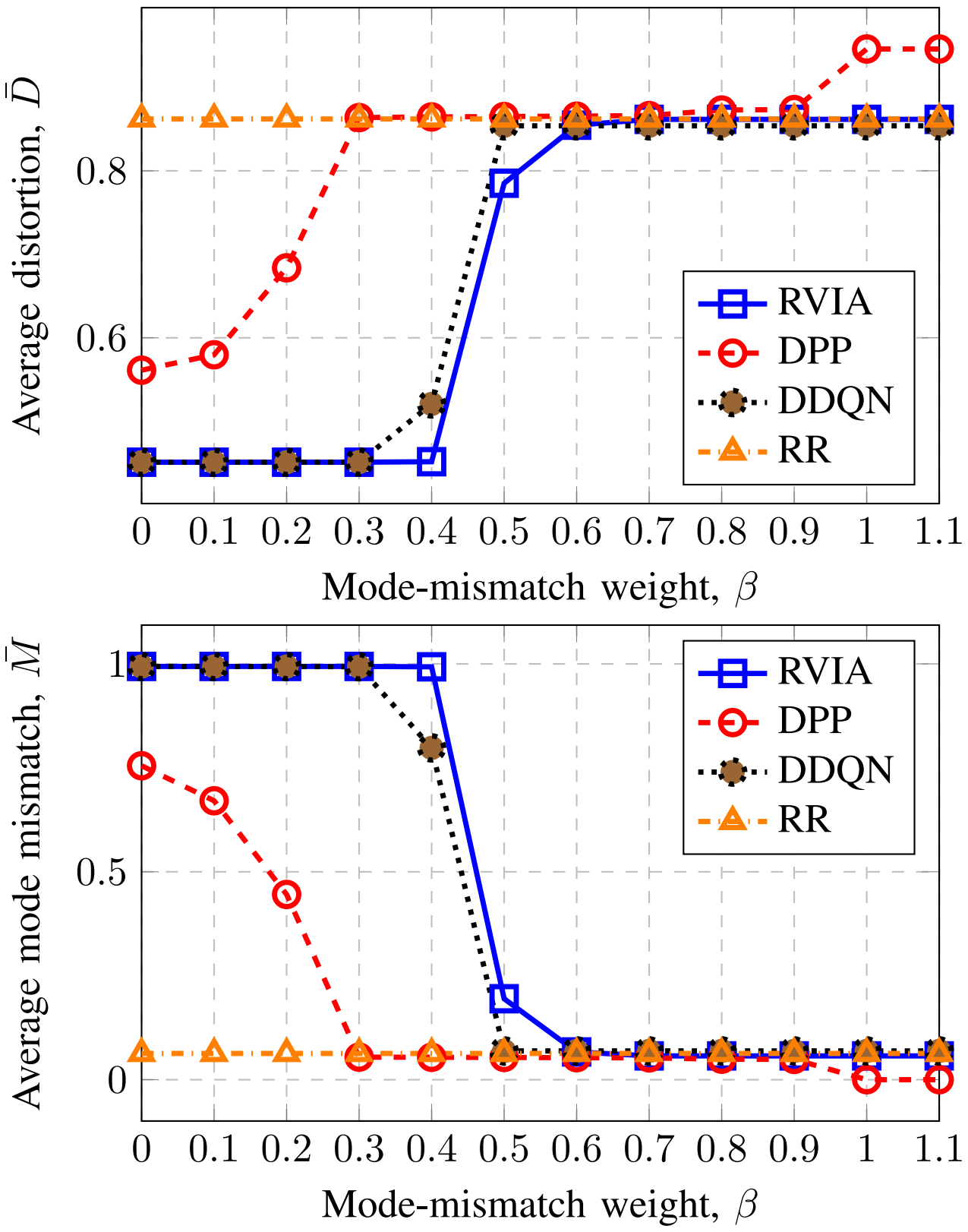
\begin{figure}[!t]
\centering
\begin{minipage}{0.48\textwidth}
\centering
\begin{tikzpicture}
\begin{axis}[
    width=0.98\linewidth,
    height=5.9cm,
    xlabel={Mode-mismatch weight, $\beta$},
    ylabel={Average distortion, $\bar D$},
    xmin=0, xmax=1.1,
    xtick={0,0.1,0.2,0.3,0.4,0.5,0.6,0.7,0.8,0.9,1,1.1,2,4},
    grid=both, grid style=dashed,
    unbounded coords=discard,
    legend style={at={(0.97,0.47)},anchor=north east},
    legend cell align=left,
]
\addplot+[color=blue,mark=square,mark options={solid},
line width=1.3pt,mark size=3pt]
    coordinates {
        (0,0.4510378571)(0.1, 0.4510378571) (0.2, 0.4510378571) (0.3, 0.4510378571) (0.4,0.4516196121) (0.5,0.7851289676)(0.6,0.8546366380)(0.7, 0.8616419339) (0.8, 0.8616419339)(0.9, 0.8616419339)(1,0.8616419339)(1.1,0.8616419339) (2,0.944521) (4,0.944521)
    };
\addlegendentry{RVIA}

\addplot+[color=red,dashed,mark=o,mark options={solid},
line width=1.3pt,mark size=3pt]
    coordinates {
        (0,0.5612175484)(0.1,0.5797122425)(0.2,0.6838410271)(0.3,0.8637512649)(0.4,0.8645536528)(0.5,0.8650319989)(0.6,0.8654758405)(0.7,0.8661793237)(0.8,0.8728123187)(0.9,0.8733663038) (1,0.9459021704)(1.1,0.9459021704) (2,0.9459021704) (4,0.9459021704)
    };
\addlegendentry{DPP}

\addplot+[color=black,dotted,mark=*,
line width=1.3pt,mark size=3pt]
    coordinates {
        (0,0.4510077823 )(0.1,0.4510077823 )(0.2,0.4510077823 )(0.3,0.4512090957 ) (0.4,0.5208174187  ) (0.5,0.8538946761 )(0.6,0.8538946761 )(0.7,0.8538946761 )(0.8,0.8538946761 )(0.9,0.8538946761 )(1,0.8538946761 )(1.1,0.8538946761 ) 
    };
\addlegendentry{DDQN}

\addplot+[color=orange,dashdotted,mark=triangle,
mark options={solid},line width=1.3pt,mark size=3pt]
    coordinates {
        (0.0,0.8621082466) (0.1,0.8621082466)(0.2,0.8621082466)(0.3,0.8621082466)(0.4,0.8621082466)(0.5,0.8621082466)(0.6,0.8621082466)(0.7,0.8621082466)(0.8,0.8621082466)(0.9,0.8621082466)(1.0,0.8621082466)(1.1,0.8621082466)
    };
\addlegendentry{RR}

\end{axis}
\end{tikzpicture}
\end{minipage}
\vfill
\begin{minipage}{0.48\textwidth}
\centering
\begin{tikzpicture}
\begin{axis}[
    width=0.98\linewidth,
    height=5.9cm,
    xlabel={Mode-mismatch weight, $\beta$},
    ylabel={Average mode mismatch, $\bar M$},
    xmin=0, xmax=1.1,
    xtick={0,0.1,0.2,0.3,0.4,0.5,0.6,0.7,0.8,0.9,1,1.1,2,4},
    grid=both, grid style=dashed,
    unbounded coords=discard,
    legend style={at={(0.97,0.97)},anchor=north east},
    legend cell align=left,
]
\addplot+[color=blue,mark=square,mark options={solid},
line width=1.3pt,mark size=3pt]
    coordinates {
        (0,0.9938833333)(0.1, 0.9938833333) (0.2, 0.9938833333)(0.3, 0.9938833333)(0.4,0.9929912641)(0.5,0.1947125099)(0.6,0.0667569830)(0.7,0.0572080268) (0.8,0.0572080268)(0.9,0.0572080268) (1,0.0572080268)(1.1,0.0572080268) (2,0) (4,0)
        
    };
\addlegendentry{RVIA}

\addplot+[color=red,dashed,mark=o,mark options={solid},
line width=1.3pt,mark size=3pt]
    coordinates {
        (0, 0.7550209689)(0.1,0.6708098886)(0.2,0.4455050382) (0.3,0.0542544408) (0.4,0.0538832965)(0.5,0.0535377076)(0.6,0.0528970984)(0.7,0.0523957428)(0.8,0.0492831236)(0.9,0.0488274115) (1,0)(1.1,0) (2,0) (4,0)
    };
\addlegendentry{DPP}

\addplot+[color=black,dotted,mark=*,
line width=1.3pt,mark size=3pt]
    coordinates {
        (0,0.9936822222)(0.1,0.9936822222)(0.2,0.9936822222)(0.3,0.9931177778) (0.4,0.7979903160 )(0.5,0.0692025766 ) (0.6,0.0692025766 )(0.7,0.0692025766 )(0.8,0.0692025766 )(0.9,0.0692025766 )(1,0.0692025766 )(1.1,0.0692025766 )
    };
\addlegendentry{DDQN}

\addplot+[color=orange,dashdotted,mark=triangle,
mark options={solid},line width=1.3pt,mark size=3pt]
    coordinates {
        (0.0,0.0631116432)(0.1,0.0631116432)(0.2,0.0631116432)(0.3,0.0631116432)(0.4,0.0631116432)(0.5,0.0631116432)(0.6,0.0631116432)(0.7,0.0631116432)(0.8,0.0631116432)(0.9,0.0631116432)(1.0,0.0631116432)(1.1,0.0631116432)
    };
\addlegendentry{RR}

\end{axis}
\end{tikzpicture}
\end{minipage}
\caption{Effect of the mode-mismatch weight $\beta$ on
(a) the average tracking distortion and (b) the average
mode-mismatch probability, where $N=4$, $U=2$, $p_a=0.85$,
$p_s=0.20$, and $\tau^{\max}=0.30$.}
\label{fig:beta_components}
\end{figure}

Fig.~\ref{fig:beta_components} illustrates the effect of the mode-mismatch weight $\beta$ on the average tracking distortion and mode-mismatch probability. As $\beta$ increases, the policies increasingly prioritize reducing the mode mismatch, generally at the expense of a higher tracking distortion. For small values of $\beta$, RVIA and DDQN mainly focus on source tracking and achieve substantially lower distortion than DPP and RR, while tolerating a high mode-mismatch probability. Their behavior remains almost unchanged up to $\beta\approx0.3$, indicating that the mismatch penalty is not yet large enough to alter their decisions. As $\beta$ increases further, both RVIA and DDQN exhibit a clear transition toward lower mode mismatch, accompanied by a noticeable increase in tracking distortion. DPP starts reducing the mode mismatch at smaller values of $\beta$ and therefore exhibits a more gradual tradeoff between the two components. In the intermediate-$\beta$ region, the adaptive policies operate with relatively small mode mismatch, while maintaining different levels of tracking distortion. In contrast, RR is independent of $\beta$ and consequently exhibits constant distortion and mode-mismatch probability. Overall, the results show that $\beta$ directly controls the balance between tracking accuracy and operating-mode consistency: small values favor accurate source tracking, whereas increasing $\beta$ shifts the policies toward reducing mode mismatch.

\subsection{Effect of the Desired-Mode Mapping}
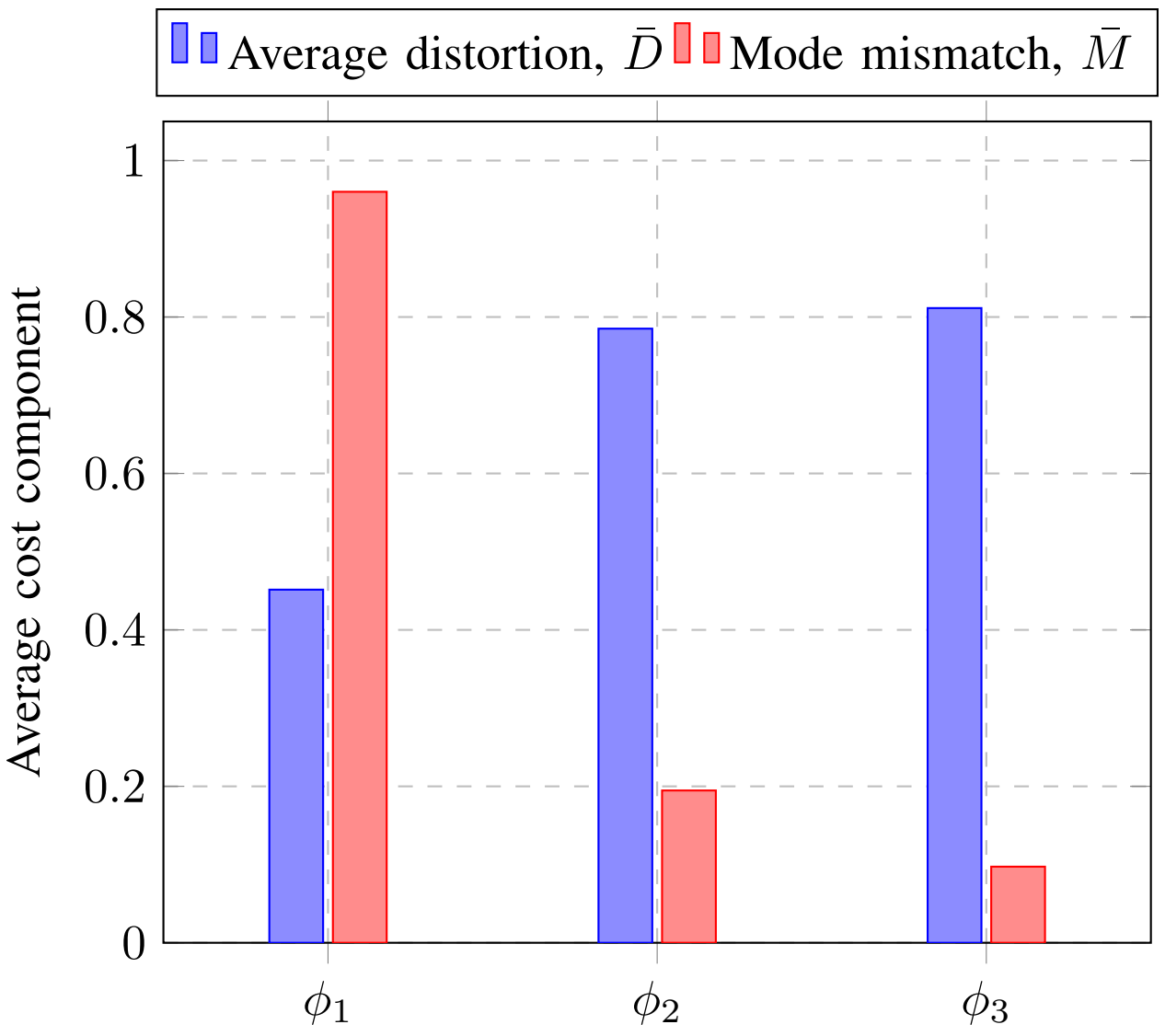
\begin{figure}[!t]
\centering
\begin{tikzpicture}
\begin{axis}[
    ybar,
    width=0.98\linewidth,
    bar width=11pt,
    ymin=0,
    ymax=1.05,
    ylabel={Average cost component},
    symbolic x coords={$\phi_1$,$\phi_2$,$\phi_3$},
    xtick=data,
    enlarge x limits=0.25,
    grid=both,
    grid style=dashed,
    legend style={
        at={(0.5,1.03)},
        anchor=south,
        legend columns=2
    },
    legend cell align=left,
]
\addplot+[fill=blue!45,draw=blue]
coordinates {
    ($\phi_1$,0.4514609603)
    ($\phi_2$,0.7851289676)
    ($\phi_3$,0.8114093175)
};
\addlegendentry{Average distortion, $\bar D$}

\addplot+[fill=red!45,draw=red]
coordinates {
    ($\phi_1$,0.9600957226)
    ($\phi_2$,0.1947125099)
    ($\phi_3$,0.0973162402)
};
\addlegendentry{Mode mismatch, $\bar M$}

\end{axis}
\end{tikzpicture}

\caption{Effect of the desired-mode mapping $\phi(\cdot)$ on the average tracking distortion and mode-mismatch probability under RVIA, where $N=4$, $U=2$, $p_a=0.85$, $p_s=0.20$, $\beta=0.5$, and $\tau^{\max}=0.30$.}
\label{fig:phi_sensitivity}
\end{figure}

Fig.~\ref{fig:phi_sensitivity} investigates the effect of the desired-mode mapping $\phi(\cdot)$ on the system performance. To isolate the impact of the mapping itself, we use RVIA as a representative policy throughout this experiment. We consider three threshold-based mappings: $\phi_1$ assigns mode~1 only to $\hat X=1$ and mode~2 to $\hat X\in\{2,3,4\}$, $\phi_2$ assigns mode~1 to $\hat X\in\{1,2\}$ and mode~2 to $\hat X\in\{3,4\}$, while $\phi_3$ assigns mode~1 to $\hat X\in\{1,2,3\}$ and mode~2 only to $\hat X=4$. The observed tradeoff can be explained by the different source dynamics under $P^1$ and $P^2$. In particular, $P^2$ has a stronger tendency to move the source toward the lower states, whereas $P^1$ allows the source to remain more broadly distributed over the state space. Under $\phi_1$, mode~2 is desired for most estimated states, so the source operates more frequently according to $P^2$. This concentrates the source toward the lower states and makes it easier to track, which results in the smallest distortion. However, the switching boundary is then between states~1 and~2. Since $P^2$ frequently drives the source toward state~1, while $P^1$ can move it away from state~1 again, the desired mode changes relatively often across this boundary. Because the actual mode follows these changes only after successful command delivery, this leads to a high mode-mismatch probability. As the switching boundary moves to larger states in $\phi_2$ and $\phi_3$, mode~2 is selected less frequently and the source spends more time evolving according to $P^1$. Consequently, the tracking distortion increases, but the desired mode changes less frequently and the actual mode can remain aligned with it for longer periods, which substantially reduces the mode mismatch. The results therefore show that the choice of $\phi(\cdot)$ affects performance through both the desired-mode definition and its interaction with the controlled transition matrices, and demonstrate that the proposed framework can accommodate different controller-side mode-selection rules.

\section{Conclusions}\label{clc}
We studied goal-oriented real-time tracking and control of a controlled Markov source in a pull-based status update system with unreliable command and status-update links. Unlike conventional tracking systems with passive source dynamics, the operating command changes the source transition law, which couples information acquisition, tracking, and control over time. We formulated the problem of minimizing the long-term average tracking distortion and operating-mode mismatch subject to an average status-update transmission constraint as a C-POMDP and derived a joint belief over the source state and its operating mode. To solve the resulting constrained belief-MDP, we developed an RVIA-based model-aware policy using an $\epsilon$-reachable finite belief approximation, together with DPP and DDQN policies that operate directly on the continuous joint-belief state. Numerical results showed that RVIA achieves the lowest objective, while DDQN closely follows its performance, and that the benefit of belief-dependent scheduling is most pronounced when status-update resources are limited. In particular, under a tight communication budget, the policies make extensive use of command-only actions, which allows the source operating mode to be adjusted without consuming status-update resources; in the considered setting, this mechanism provides a performance gain even when no status-update transmissions are allowed. The results also showed that increasing the mode-mismatch weight shifts the policy from tracking-oriented decisions toward maintaining the desired operating mode, while the sensitivity to different desired-mode mappings demonstrates that the mapping affects performance through its interaction with the controlled source-transition dynamics.
\appendices

\bibliographystyle{IEEEtran}
\bibliography{short-conf,short-jour,Main}

\end{document}